\documentclass[trackchanges, twocolumn]{aastex701}

\usepackage{xspace}

\newcommand{\enzo}{\texttt{Enzo}\xspace}
\newcommand{\renaissance} {\texttt{Renaissance}\xspace}

\newcommand{\yt} {\texttt{yt}\xspace}
\newcommand{\ytree} {\texttt{ytree}\xspace}
\newcommand{\fsps} {\texttt{FSPS}\xspace}
\newcommand{\powderday} {\texttt{Powderday}\xspace}
\newcommand{\hyperion} {\texttt{Hyperion}\xspace}
\newcommand{\cloudy} {\texttt{Cloudy}\xspace}

\newcommand{\sphinx} {\texttt{SPHINX}\xspace}
\newcommand{\thesan} {\texttt{THESAN}\xspace}

\newcommand{\illustristng} {\texttt{IllustrisTNG}\xspace}
\newcommand{\astrid} {\texttt{ASTRID}\xspace}

\newcommand{\moray} {\texttt{MORAY}\xspace}

\begin{document}

\title{JWST Predictions for $z >$ 10 Galaxies from the Renaissance Simulations - II: Emission Lines}

\author[orcid=0009-0009-8242-0570,gname=Samantha, sname=Hardin]{Samantha E. Hardin}
\affiliation{Center for Relativistic Astrophysics, Georgia Institute of Technology, 837 State Street, Atlanta, GA 30332, USA}
\email[show]{shardin31@gatech.edu}  

\author[orcid=0000-0003-1173-8847,gname=John, sname=Wise]{John H. Wise} 
\affiliation{Center for Relativistic Astrophysics, Georgia Institute of Technology, 837 State Street, Atlanta, GA 30332, USA}
\email{jwise@physics.gatech.edu}

\author[orcid=0009-0004-3017-0673, gname=Emily]{Emily K. Troutman}
\affiliation{Center for Relativistic Astrophysics, Georgia Institute of Technology, 837 State Street, Atlanta, GA 30332, USA}
\email{etroutman6@gatech.edu}

\begin{abstract}

JWST has detected the most distant galaxies ever with 14 spectroscopically confirmed galaxies at redshifts $z > 10$. In this age of high redshift observations from both JWST and future telescopes, a need has arisen for predictions to infer galaxy properties from simulations tailored for this regime. Here, we present emission line luminosities and diagnostic ratios from the \renaissance Simulations for comparison with JWST data and to guide future observational campaigns. We find that the \renaissance galaxies have similar ratios, but with a large spread over 2--3 orders of magnitude, as the few $z > 10$ JWST galaxies that have available high redshift emission line ratios, in particular for [O\textsc{iii}]/[O\textsc{ii}], ([O\textsc{ii}] + [O\textsc{iii}])/H$\beta$, and [Ne\textsc{iii}]/[O\textsc{ii}]. We find that the majority of our galaxies align with emission line ratios indicating strong, bursty star formation. Although the scatter is large, there are overall trends in the medians and distributions in these diagnostic ratios with metallicity, and thus with star formation rate, because of the inherent link between metal enrichment and star formation.  We also find a relation between H$\alpha$ luminosity and star formation rate that follows a similar slope as the present-day relation but with its normalization boosted by a factor of three. Overall, the \renaissance galaxies give us insight to interpret the nature of emission lines in high redshift galaxies and predict future observations at lower masses than the $z > 10$ JWST galaxies. 



\end{abstract}



\section{Introduction}
\label{intro}

In recent years, there has been an influx of high redshift observations thanks to the launch of JWST with 14 spectroscopically confirmed galaxies with $z > 10$ to date \citep{Bunker_2023, robertson_2022, curtislake2023spectroscopicconfirmationmetalpoorgalaxies, arrabel_maisies_galaxy, Wang_UNCOVER, Finkelstein_2023, finkelstein_maisies, naidu_glass, glass_early_report_castellano, Carniani_2024, naidu2025cosmicmiracleremarkablyluminous, donnan2026spectroscopicconfirmationlargeluminous}. With these new observations, there is a demand for mock observations from high redshift simulations to give insight into the expected properties of and physical processes within these high redshift galaxies. \par 

Thus far, there have been limited observations of emission lines for spectroscopically confirmed JWST galaxies at $z > 10$. JWST is able to measure strong rest-frame optical lines, which are [O\textsc{ii}], [Ne\textsc{iii}], H$\beta$, and [O\textsc{iii}], and the Balmer /4000$\textup{\r{A}}$ breaks, in the range of $z \sim 8 - 9$, that trace AGN and regular star formation \citep{eisenstein2023overview, spectroscopy_JWST_overview, ism_condition_JWST_overview, excitation_JWST_overview, ionization_parameter_JWST_overview}. The galaxy GS-z14-0 has an [O\textsc{iii}]/H$\beta$ ratio that is significantly smaller than in galaxies at $z \approx 8$, indicating the [O\textsc{iii}] doublet substantially contributes to the galaxies flux and implies that the galaxy has a low gas phase metallicity of $0.1 \ \textup{Z}_{\odot}$ \citep{helton_photodetection_GSz14_1}. \cite{curtislake2023spectroscopicconfirmationmetalpoorgalaxies} reports low metallicities with probability distributions peaking at around $\textup{log(Z/Z}_{\odot}) = -2$ for GS-z10-0 and GS-z11-0 and $\textup{log(Z/Z}_{\odot}) = -1.5$ for GS-z12-0 and GS-z13-0 modelled with BEAGLE. \cite{Bunker_2023} finds that GN-z11 could be powered by an AGN or star formation due to the detection of weak He\textsc{ii}$\lambda$1640 and C\textsc{iv}$\lambda\lambda 1548, 1550$ lines, an AGN indicator, and the Balmer line, primarily produced by star formation; ultimately, there is not enough current observational evidence to strongly point to either. They further detect the rare emission lines N\textsc{iv}$\lambda$1486 and N\textsc{iii}$\lambda$1748, which suggest a high N/O ratio, and find a high ionization parameter from additional emission line detections. GLASS-z12 has emission lines that could indicate either an AGN or star formation as the primary ionizing source, but \cite{glass_z12_emission_lines} favors star formation because of a low [Ne\textsc{iv}]/N\textsc{iv}] ratio and the existence of a C\textsc{iv} doublet, which is often found in star forming galaxies. In general, we expect strong indicators of intense star formation and low metallically in these early galaxies that is difficult to disentangle from AGN signatures. \par 

In the rest-UV frame, the emission lines that are expected at high redshifts are C\textsc{iv}$\lambda\lambda 1548, 1550$, He\textsc{ii}$\lambda$1640, O\textsc{iii}]$\lambda$1663, and C\textsc{iii}]$\lambda$1909, which are the strongest lines in AGN and/or massive, metal-free Population III (Pop III) stars \citep{Bunker_2023, spectroscopy_JWST_overview, eisenstein2023overview, Hsiao_triply_lensed, star_formation_enrichment}. He\textsc{ii}$\lambda$1640 should be present in extremely metal-poor galaxies, and C\textsc{iii}]$\lambda$1909 is prominent in low metallicity galaxies \citep{curtislake2023spectroscopicconfirmationmetalpoorgalaxies}. \par 

While we do not include AGN or Pop III stars in this analysis, we plan to analyze mock observations of the \renaissance Simulations in our future work with the inclusion of Pop III stars. While \renaissance does include Pop III stars, it does not contain AGN, but we defer to other simulations that include AGN for predicted signatures, such as \illustristng \citep{illustris_tng, interacting_galaxies_illustristng, structure_stars_black_holes_illustristng, x_ray_signatures_illustristng}, \astrid \citep{astrid_galaxies, astrid, chen}, and \thesan \citep{thesan_intro, thesan_escape_fractions, thesan_morphology}. \par

In Paper I \citep{hardin2026jwstpredictionsz}, we presented the global properties, morphology, and photometry from mock observations created by \powderday from the galaxies in the \renaissance Simulations. Here, we present the emission lines calculated, revealing further information about these galaxies' physical properties and allowing us to further probe into the Epoch of Reionization. \par

Due to the \renaissance Simulations' high resolution and limited volume, the \renaissance Simulations do not evolve galaxies beyond a mass range of $\textrm{M}_{*} \gtrsim 10^7 \ \textrm{M}_{\odot}$. We found that the \renaissance Simulations' galaxies are representative of the low mass counterparts of the spectroscopically confirmed JWST $z > 10$ galaxies, where the \renaissance Simulations values followed the same trends as the JWST $z > 10$ galaxies for stellar mass, star formation rate (SFR), half light radii, absolute UV magnitude, and colors. Figure 4 in Paper I shows the SFR as a function of stellar mass where \renaissance transitions into the JWST galaxies in all simulation regions, with some small overlap in stellar mass with the JWST galaxies in the Rarepeak region. The JWST galaxies do not perfectly overlap with the Normal region at $z = 12.5$ despite the fact that all JWST $z > 10 $ galaxies have redshifts out to $z = 14.44^{+0.02}_{-0.02}$ for MoM-z14 \citep{naidu2025cosmicmiracleremarkablyluminous} due to JWST's sensitivity limiting the amount of lower mass, spectroscopically confirmed $z > 10$ galaxies JWST has observed \citep{adamo2024billionyearsaccordingjwst, stark2025observationsgalaxieserajwst}. We found that the \renaissance galaxies are extremely compact galaxies with intense, bursty central star formation. \par

Previous mock observations of the \renaissance Simulations that used \cloudy to create emission lines have found that stellar feedback in lower mass galaxies causes more variability in the [O\textsc{iii}]/H$\beta$, [O\textsc{iii}] equivalent width (EW), and C\textsc{iii}] EW due to growth from accreting cool gas; these halos have early, bursty star formation causing high [O\textsc{iii}]/H$\beta$ ratios. BPT diagrams for \renaissance of [O\textsc{iii}]/H$\beta$ versus S\textsc{ii}/H$\alpha$ and [O\textsc{iii}]/H$\beta$ versus  N\textsc{ii}/H$\alpha$ show almost all of the galaxies are primarily star forming galaxies rather than galaxies powered by active galactic nuclei \citep[AGN;][]{renaissance_emission_lines}. \par

This paper is organized as follows: Section \ref{method} describes how we compute the emission lines using \powderday and \cloudy; Section \ref{results} presents the emission line luminosities and emission line ratios; Section \ref{discussion} compares our results with the \sphinx simulations and discusses caveats of our work; Section \ref{conclusion} summarizes our findings.

\section{Methodology}
\label{method}

\subsection{The Renaissance Simulations}

The \renaissance Simulations \citep{oshea2015probing} are high resolution zoom-in simulations that focus on the first generations of stars and galaxies run with \enzo \citep{bryan_enzo_2014, Brummel-Smith2019}, an adaptive mesh-refinement code. They are set in a comoving volume of $(40 \ \textup{cMpc})^3$ with its highest spatial resolution being 19 cpc, where the ``c" denotes comoving units. The simulations contain 2,000 galaxies within three regions, the Rarepeak ($135 \ \textup{cMpc}^3$), Normal ($220 \ \textup{cMpc}^3$), and Void ($220 \ \textup{cMpc}^3$), representing an overdensity, a mean density, and an underdensity, respectively. The Rarepeak, Normal, and Void regions were evolved to $z = 15$, $z = 12.5$, and $z = 8$, starting from $z = 99$. \par

\renaissance houses both Population II (Pop II) stars, which are metal-poor, and around 10,000 Population III (Pop III) stars, which are metal-free. We do not include Pop III stars in this analysis. The Pop III stellar masses are sampled from a top heavy IMF with a characteristic mass of  $40 \ \textup{M}_{\odot}$ and mass-dependent stellar endpoints \citep{heger}. These Pop III stars formed within dense molecular clouds in dark matter halos with masses $\textup{M} < 10^8 \ \textup{M}_{\odot}$. The Pop II stars are modeled with a Salpeter IMF \citep{Salpeter_fxn} in gas clouds that are Jeans resolved, producing $1.12 \times 10^{46} \ \textup{erg} \ \textup{M}_{\odot}^{-1}$ of ionizing radiation from a monochromatic spectrum of $21.6 \ \textup{eV}$. The radiative transfer equation is solved in an operator split manner with the hydrodynamics with \enzo + \moray \citep{wiseandabel, wise_birth_2011, wisevasiliy}. The star particles in the simulation are treated as point sources and producing Lyman-Werner and hydrogen ionizing radiation \citep{wise_abel_supernova, wise_birth_of_galaxy_radiation}. We interact with \renaissance data using \yt \citep{yt}. 

We calculate the stellar mass $M_*$, metallacities, and SFR $\Psi$ from a \ytree \citep{ytree} analysis pipeline. We also compute the specific star formation rate (sSFR) $\Psi_{\textup{S}} = \Psi/M_{*}$.  \par 

\subsection{Calculating the emission lines using Powderday}

We use \powderday \citep{Narayanan_2021}, a dust-radiative transfer package, to create synthetic images and spectral energy distributions (SEDs) of the galaxies. \powderday uses \fsps \citep{conroy_2009, conroy_gunn_2009, conroy_gunn_2010} to create SEDs for the stars input from simulation data, treating them as point sources. We choose a Kroupa IMF \citep{kroupa_IMF} for \fsps. We transport $10^6$ photon packets per point source, which are randomly sampled from the point sources based on their luminosities, with \hyperion \citep{hyperion} through a dusty medium using a Monte Carlo ray-tracing technique. \hyperion is run on the grid produced by \enzo. We choose a present-day dust model to limit uncertainties \citep{dust_draine_2001, dust_draine_2003, hyperion} taken from a parameter file given in \powderday and a constant dust-to-metals ratio of $0.4$ \citep{Li_dtm}. For a more in depth discussion of our choice of a present-day dust model, see Paper I and references therein \citep{Li_dtm, schneider_dust_review, mckinney_dust_sn, palla_alma_dust} as evidence for an incomplete model of dust in the early Universe.  Finally, \cloudy \citep{cloudy_2013, cloudy} creates the emission lines from these point sources. \par

An interface with \cloudy is included in \powderday to generate more accurate SEDs of galaxies by integrating nebular emission with \fsps; the contribution from emission lines is important to include to arrive at an accurate total flux from the stellar population and their unresolved gaseous environments. \powderday has the capability to compute the nebular emission of the ISM associated with each star particle through either \cloudy lookup tables for SPS (single stellar population) models or running \cloudy models on the fly. We have chosen to use the ``on the fly" approach to account for the stars with ages $> 10 \ \textup{Myr}$ in \renaissance for which the \cloudy lookup tables do not consider. To produce emission lines with this approach, we set up \cloudy to consider a static, dust-free sphere of H\textsc{ii} surrounding each star particle to calculate the emission lines of each star, only including photons with energy $> 13.6$ eV. The spherical  H\textsc{ii} region has an inner radius of $10^{19} \ \textup{cm}$ and a constant H\textsc{ii} number density of $100 \ \textup{cm}^{-3}$ \citep{Narayanan_2021}. \cloudy considers a stellar floor of $< 1$ Myr due to constraints in \fsps, and star particles aged $< 10$ Myr are divided into smaller star particles with the same metallicity and age as the star particle from which they were derived in order to avoid overproduction of ionizing photons for large star particles. For a more complete overview of \cloudy's modeling parameters, see \citet{Garg_cloudy_BPT} and integration into \powderday. \par

The emission line ratios we calculate and the acronyms with which we refer to these emission lines throughout the paper are listed in Table \ref{table}. 

\begin{deluxetable*}{ccc} 
\tablewidth{0pt}
\tablecaption{Emission line ratios presented in this work}
\tablehead{
\colhead{Notation} & \colhead{Emission line ratios} & \colhead{Diagnostic relationship} \\
}
\startdata
O3 & \lbrack O\textsc{iii}\rbrack$\lambda$5007/H$\beta$ & AGN indicator\\
O2 & \lbrack O\textsc{ii}]$\lambda$3727/H$\alpha$ & Metallicity indicator\\
O1 & \lbrack O\textsc{i}]$\lambda$6302/H$\alpha$ & AGN indicator; traces extended partially ionized regions\\
N2 & \lbrack N\textsc{ii}]$\lambda$6584/H$\alpha$ & Metallicity indicator\\
S2 & \lbrack S\textsc{ii}]$\lambda$6731/H$\alpha$ & AGN indicator; traces low-ionization regions\\
Ne3 & \lbrack Ne\textsc{iii}]$\lambda$3869/H$\alpha$ & Spectral hardness indicator\\
O33 & \lbrack O\textsc{iii}]$\lambda$4364/[O\textsc{iii}]$\lambda$5007 & Temperature indicator\\
O32 & \lbrack O\textsc{iii}]$\lambda$5007/[O\textsc{ii}]$\lambda$3727 & Ionization state indicator\\
Ne3O2 & \lbrack Ne\textsc{iii}]$\lambda$3869/[O\textsc{ii}]$\lambda$3727 & Spectral hardness and ionization state indicator\\
R23 & (\lbrack O\textsc{ii}]$\lambda$3727 + [O\textsc{iii}]$\lambda$5007)/H$\beta$ & Metallicity indicator\\
\enddata
\end{deluxetable*}
\label{table}

\subsection{Data Access}

The Renaissance Simulations' data products, analysis tools, and setup instructions are available online on the website The Renaissance Simulation Vault.\footnote{\url{https://www.firstgalaxies.physics.gatech.edu/}} On the site users can navigate to the Data Access page to download the complete dataset for Rarepeak, Normal, and Void regions as well as individual halos within each region. The Data Access page also has an interactive table that allows users to filter individual halos by region, redshift, and Pop II and Pop III stellar mass and number. There are several types of resources to get started using this data. For example, there is a virtually hosted JupyterLab environment with the required packages and software preconfigured along with starter data and code, and there is a GitHub repository that can be cloned to reproduce the starter environment locally, and a copy-and-paste code examples for data exploration and simple analysis. Finally, there is a chance to understand the data structures and attributes on the website page Explore the Data.

\section{Results}
\label{results}

\subsection{Emission line luminosities versus SFR}

\begin{figure*}[t!]
\includegraphics[width = \textwidth]{
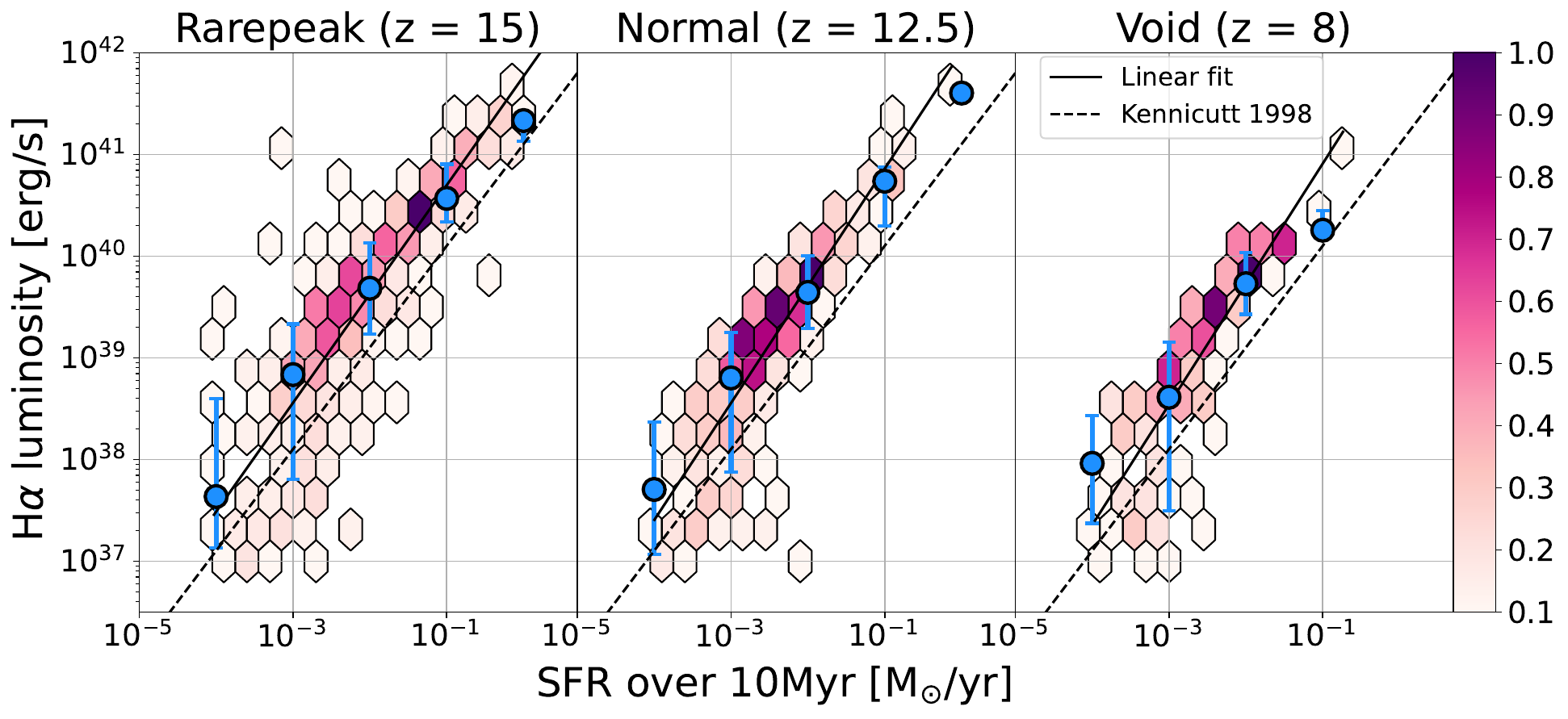}
\caption{The luminosity of the H$\alpha$ emission line in each galaxy as a function of SFR in the Rarepeak (left), Normal (middle), and Void (right) regions. The hexbins are normalized to one with the maximum number of galaxies in a hexbin in each region are $60$, $29$, and $10$ for the Rarepeak, Normal, and Void regions, respectively.  The blue points are the median values of the H$\alpha$ luminosities with 1$\sigma$ error bars. The dotted line represents the low-redshift delineation between the primarily star forming region along the line, the region attenuated by dust below the line, and the region powered by active galactic nuclei above the line \citep{halpha_line_real}. The solid black line shows a linear fit of the \renaissance galaxies. 
\label{fig:H_alpha_SFR}}
\end{figure*}

\begin{figure*}[ht]
\includegraphics[width = \textwidth]{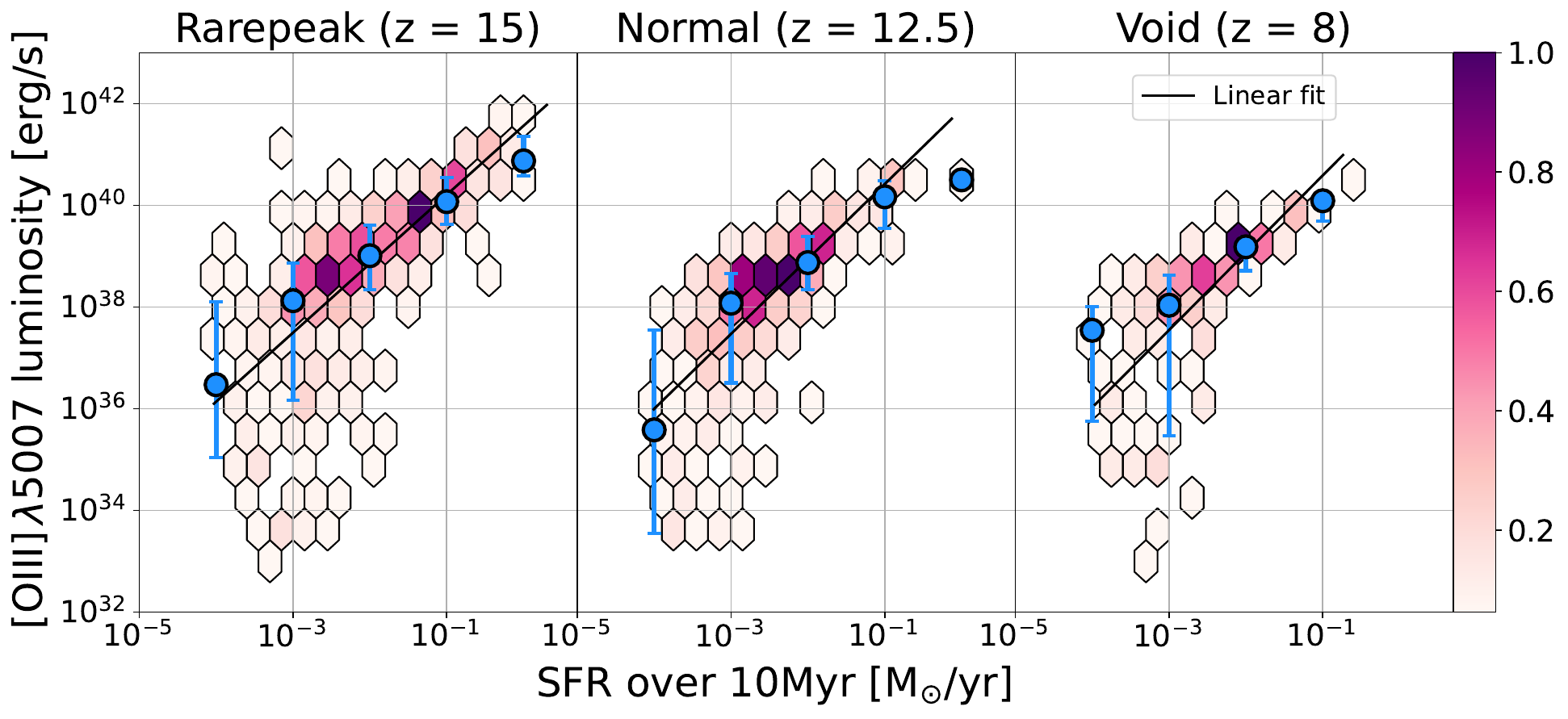}
\caption{The flux of the [O\textsc{iii}]$\lambda$5007 emission line in each galaxy as a function of SFR in the Rarepeak, Normal, and Void region, respectively. The hexbins are normalized to one with the maximum number of galaxies in a hexbin in each region are $58$, $34$, and $16$ for the Rarepeak, Normal, and Void regions, respectively,  with the blue points representing the median values of the [O\textsc{iii}]$\lambda$5007 luminosities with 1$\sigma$ error bars.
\label{fig:OIII_5007_SFR}}
\end{figure*}

Figure \ref{fig:H_alpha_SFR} shows the H$\alpha$ emission line luminosity as a function of the SFR of the \renaissance galaxies in the Rarepeak, Normal, and Void regions. The blue points are the median values of with $1 \sigma$ error bars, where the black line shows a linear fit of them. The dotted line marks a standard estimate between galaxies powered by star formation, shown along the line, the galaxies strongly attenuated by dust, shown below the line, and the galaxies powered by AGN, shown above the line \citep[e.g.][]{halpha_line_real}. While the \renaissance galaxies follow a similar trend with some scatter, their medians are a factor of $2 - 3$ above this present-day empirical relation despite the fact \renaissance does not contain AGN. We fit the power law
\begin{equation}
    \label{eqn:halpha}
    \log_{10}\left(\frac{L_{\rm x}}{\textrm{erg s}^{-1}}\right) = \alpha + \beta \log_{10}\left( \frac{\textrm{SFR}}{\textrm{M}_\odot \; \textrm{yr}^{-1}} \right)
\end{equation}
to all galaxies for each region. Here $\alpha = (41.8 \pm 0.0, 41.0 \pm 0.1, 42.1 \pm 0.2, 41.10)$ and $\beta = (1.07 \pm 0.02, 1.15 \pm 0.03, 1.18 \pm 0.06, 1)$ for the Rarepeak, Normal, Void, and \citet{halpha_line_real}, respectively, and $x = \textrm{H}\alpha$ denotes the emission line.


The median H$\alpha$ luminosities are boosted likely due to the strong ionization produced by the young, massive stars in the \renaissance Simulations produced by early, bursty metal-poor star formation. In general, as the star formation increases, there are fewer galaxies below the line because these more massive galaxies continually form stars, whereas smaller galaxies undergo quiescent phases with little to no star formation and thus H$\alpha$ emission. These trends are seen similarly in the Rarepeak, Normal, and Void regions, with the lower large-scale overdensities in the Void and Normal region causing fewer galaxies with higher SFRs; the Void region also houses significantly fewer galaxies than the Rarepeak or Normal regions. \par 

Figure \ref{fig:OIII_5007_SFR} shows the luminosity of the [O\textsc{iii}]$\lambda$5007 emission line as a function of SFR in the Rarepeak, Normal, and Void region. The blue points are the medians of [O\textsc{iii}]$\lambda$5007 with $1\sigma$ error bars. We find that as the SFR increases, the luminosity of the [O\textsc{iii}]$\lambda$5007 line increases in all three regions, aligning with \renaissance's abundance of young, massive stars and intense bursty star formation that strongly ionizes the surrounding \ion{H}{2} region. The Rarepeak region contains more dense and compact galaxies than Normal and Void, explaining its higher SFRs and increased [O\textsc{iii}]$\lambda$5007 luminosity. We perform the same linear regression (Equation \ref{eqn:halpha}) for the [\ion{O}{3}] luminosity and obtain $\alpha = (41.6 \pm 0.1, 41.9 \pm 0.2, 42.1 \pm 0.4)$ and $\beta = (1.36 \pm 0.05, 1.47 \pm 0.07, 1.52 \pm 0.15)$  for the Rarepeak, Normal, and Void regions, respectively.


\subsection{BPT diagrams}


Table \ref{table2} gives all of the medians presented in Figures \ref{fig:OIII_hbeta_NII_halpha_SFR}-\ref{fig:R23_OIII5007_OII3727_SFR} as squares of the corresponding range of SFR or metallicity. 

\begin{deluxetable*}{c|cccc|cccc} 
\tablewidth{0pt}
\tablecaption{SFR and metallicity medians in the BPT diagrams}
\tablehead{
\textbf{Ratio} & 
\multicolumn{4}{c|}{\textbf{\underline{SFR}}} &
\multicolumn{4}{c}{\textbf{\underline{Metallicity}}} \\
& \textbf{Range} [$\textup{M}_{\odot}\textup{yr}^{-1}$] & Rarepeak & Normal & Void &
\textbf{Range} [Z/H] & Rarepeak & Normal & Void
}
\startdata
& \textbf{[$10^{-3}, 10^{-2}$]} & $(-2.78, -0.29)$ & $(-2.76, -0.36)$ & $(-2.76, -0.28)$ &  \textbf{$< -2.0$} & $(-2.82, -0.32)$ & $(-2.46, -0.41)$ & $(-2.85, -0.32)$ \\ O3 vs N2  & \textbf{[$0.01, 0.1$]} & $(-2.59, -0.24)$ & $(-2.47, -0.36)$ & $(-2.60, -0.22)$ & \textbf{[$-2.0, -1.0$] } & $(-2.22, +0.10)$ & $(-2.52, -0.03)$ & $(-2.48, +0.00)$ \\ & \textbf{[$0.1, 1.0$]} & $(-2.08, +0.08)$ & $(-1.52, +0.26)$ & --- & \textbf{$> -1.0$} & $(-1.47, +0.43)$ & $(-1.28, +0.35)$ & $(-1.49, +0.24)$\\ \hline 
& \textbf{[$10^{-3}, 10^{-2}$]} & $(-2.61, -0.29)$ & $(-2.57, -0.31)$ & $(-2.63, -0.28)$ &  \textbf{$< -2.0$} & $(-2.65, -0.27)$ & $(-2.57, -0.36)$ & $(-2.66, -0.28)$ \\ O3 vs S2   & \textbf{[$0.01, 0.1$]} & $(-2.31, -0.24)$ & $(-2.27, -0.31)$ & $(-2.32, -0.23)$ & \textbf{[$-2.0, -1.0$]} & $(-1.97, -0.10)$ & $(-2.31, -0.07)$ & $(-2.24, +0.00)$ \\ & \textbf{[$0.1, 1.0$]} & $(-1.66, +0.40)$ & $(-1.39, +0.26)$ & --- & \textbf{$> -1.0$} & $(-1.36, +0.43)$ & $(-1.30, +0.35)$ & $(-1.43, +0.24)$ \\ \hline 
& \textbf{[$10^{-3}, 10^{-2}$]} & $(-3.15, -0.29)$ & $(-3.18, -0.26)$ & $(-3.20, -0.28)$ &  \textbf{$< -2.0$} & $(-3.20, -0.27)$ & $(-3.18, -0.31)$ & $(-3.24, -0.28)$ \\ O3 vs O1 & \textbf{[$0.01, 0.1$]} & $(-2.54, +0.12)$ & $(-2.88, -0.26)$ & $(2.85, -0.23)$ & \textbf{[$-2.0, -1.0$]} & $(-2.59, +0.10)$ & $(-2.75, +0.07)$ & $(-2.85, +0.00)$ \\ & \textbf{[$0.1, 1.0$]} & $(-2.28, +0.40)$ & $(-2.03, +0.26)$ & --- & \textbf{$> -1.0$} & $(-2.11, +0.43)$ & $(-2.03, +0.40)$ & $(-2.32, +0.19)$\\ \hline 
& \textbf{[$10^{-3}, 10^{-2}$]} & $(-1.55, -0.27)$ & $(-1.58, -0.28)$ & $(-1.55, -0.25)$ &  \textbf{$< -2.0$} & $(-1.56, -0.27)$ & $(-1.58, -0.32)$ & $(-1.55, -0.29)$ \\ O3 vs O33 & \textbf{[$0.01, 0.1$]} & $(-1.59, -0.23)$ & $(-1.64, -0.28)$ & $(-1.63, -0.21)$ & \textbf{[$-2.0, -1.0$]} & $(-1.63, +0.07)$ & $(-1.61, -0.02)$ & $(-1.67, +0.03)$ \\ & \textbf{[$0.1, 1.0$]} & $(-1.67, +0.07)$ & $(-1.87, +0.23)$ & --- & \textbf{$> -1.0$} & $(-1.93, +0.45)$ & $(-1.90, +0.45)$ & $(-1.94, +0.31)$\\ \hline 
& \textbf{[$10^{-3}, 10^{-2}$]} & $(-1.59, +0.26)$ & $(-1.61, +0.91)$ & $(-1.55, +1.16)$ &  \textbf{$< -2.0$} & $(-1.55, +1.16)$ & $(-1.58, +1.02)$ & $(-1.55, +1.16)$ \\ O32 vs O33  & \textbf{[$0.01, 0.1$]} & $(+1.63, +0.81)$ & $(-1.64, +0.77)$ & $(-1.63, +0.83)$ & \textbf{[$-2.0, -1.0$]} & $(-1.63, +0.86)$ & $(-1.61, +0.97)$ & $(-1.61, +0.97)$ \\ & \textbf{[$0.1, 1.0$]} & $(1.67, +0.81)$ & $(-1.87, +0.41)$ & --- & \textbf{$> -1.0$} & $(-1.93, +0.61)$ & $(-1.93, +0.72)$ & $(-1.94, +0.54)$\\ \hline 
& \textbf{[$10^{-3}, 10^{-2}$]} & $(-1.59, +0.11)$ & $(-1.64, -0.06)$ & $(-1.55, +0.30)$ &  \textbf{$< -2.0$} & $(-1.55, +0.26)$ & $(-1.58, +0.18)$ & $(-1.55, +0.30)$ \\  Ne3O2 vs O33  & \textbf{[$0.01, 0.1$]} & $(-1.63, -0.05)$ & $(-1.67, -0.21)$ & $(-1.63, -0.04)$ & \textbf{[$-2.0, -1.0$]} & $(-1.63, +0.00)$ & $(-1.64, +0.03)$ & $(-1.61, +0.10)$ \\ & \textbf{[$0.1, 1.0$]} & $(-1.67, -0.05)$ & $(-1.87, -0.60)$ & --- & \textbf{$> -1.0$} & $(-1.93, -0.30)$ & $(-1.93, -0.16)$ & $(-1.94, -0.39) $\\ \hline 
& \textbf{[$10^{-3}, 10^{-2}$]} & $(-1.80, -1.59)$ & $(-1.67, -1.75)$ & $(-1.82, -1.64)$ &  \textbf{$< -2.0$} & $(-1.72, -1.66)$ & $(-1.67, -1.75)$ & $(-1.85, -1.64)$ \\  Ne3 vs O2  & \textbf{[$0.01, 0.1$]} & $(-1.47, -1.50)$ & $(-1.38, -1.61)$ & $(-1.48, -1.51)$ & \textbf{[$-2.0, -1.0$]} & $(-1.15, -1.26)$ & $(-1.38, -1.44)$ & $(-1.33, -1.26)$ \\ & \textbf{[$0.1, 1.0$]} & $(-0.87, -0.95)$ & $(-0.92, -1.40)$ & --- & \textbf{$> -1.0$} & $(-0.55, -1.16)$ & $(-0.67, -1.14)$ & $(-0.55, -1.26)$ \\ \hline 
& \textbf{[$10^{-3}, 10^{-2}$]} & $(-0.24, +1.11)$ & $(-0.30, +0.82)$ & $(-0.23, +1.17)$ &  \textbf{$< -2.0$} & $(-0.24, +1.06)$ & $(-0.24, +1.17)$ & $(-0.23, +1.17)$ \\ O32 vs R23 & \textbf{[$0.01, 0.1$]} & $(+0.21, +0.81)$ & $(-0.20, +0.65)$ & $(-0.14, +0.80)$ & \textbf{[$-2.0, -1.0$]} & $(+0.15, +0.81)$ & $(+0.12, +0.91)$ & $(+0.05, +0.98)$ \\ & \textbf{[$0.1, 1.0$]} & $(+0.50, +0.81)$ & $(+0.35, +0.31)$ & --- & \textbf{$> -1.0$} & $(+0.50, +0.50)$ & $(+0.57, +0.61)$ & $(+0.49, +0.52)$ \\ \hline 
\enddata
\end{deluxetable*}
\label{table2}

\subsubsection{[O\textsc{iii}]$\lambda$5007/H$\beta$ versus [N\textsc{ii}]$\lambda$6584/H$\alpha$}

\begin{figure}[t!]
\includegraphics[width = \columnwidth]{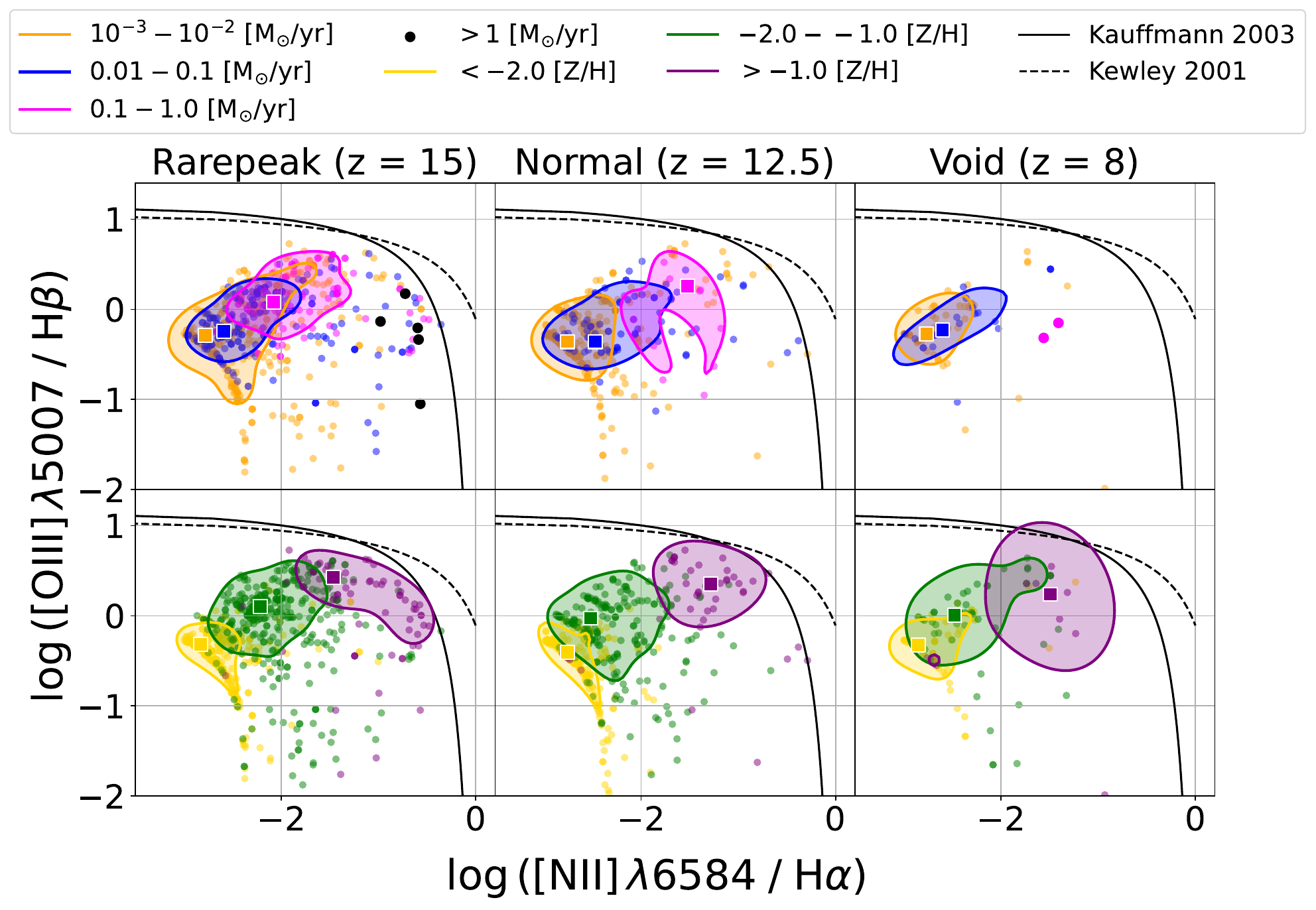}
\caption{A BPT diagram of the O3 ratio as a function of the N2 ratio for the Rarepeak (left), Normal (middle), and Void (right) regions. The contours in the top row delineate different SFR ranges of the galaxies with the square points representing the median of these contour plots. The black points in the top row are galaxies with a SFR $> 1 \ \textup{M}_{\odot} \ \textup{yr}^{-1}$. Each of the points represents a galaxy and is colored by that galaxies' SFR in the top row and metallicity in the bottom row. The solid black line is the Kauffmann line take from \cite{kauffmann_line} and the dashed black line is the Kewley line taken from \cite{Kewley_line}; each delineates the AGN region above the lines from the star forming region below the lines. 
\label{fig:OIII_hbeta_NII_halpha_SFR}}
\end{figure}

Figure \ref{fig:OIII_hbeta_NII_halpha_SFR} shows a BPT diagram of O3 as a function of N2 with the Kauffman line shown as a solid black line \citep{kauffmann_line} and the Kewley line shown as a dotted black line \citep{Kewley_line}. These lines represent the transition in the BPT diagram from a star forming region below the lines to galaxies dominated by AGN above the lines. The contours in Figure \ref{fig:OIII_hbeta_NII_halpha_SFR} show the $1 \sigma$ boundary from a kernel density estimation of the SFR (top) and stellar metallicities (bottom) with square points depicting the medians. For each of the following figures, we remove any galaxies where the SFR is zero over the final $10$ Myr of the simulations' run or the emission line ratio is zero. We disregard outlier values for each of the plots. \par 

\renaissance does not contain AGN, so it is not surprising that the line ratios almost exclusively reside in the star forming regions. While [O\textsc{iii}]$\lambda$5007 is most intense in galaxies with AGN that strongly ionize the interstellar medium (ISM), it can also be intense in regions of strong metal-poor star formation. The H$\beta$ line is strong in both primarily star forming galaxies and AGN regions. Therefore, while the O3 ratio does not pass into the AGN region, it is still close to the Kauffmann and Kewley lines because of the massive metal-poor stars with high surface temperatures strongly ionizing the gas in early galaxies, but H$\beta$ is still stronger than [O\textsc{iii}]$\lambda$5007 because of the high gas densities and temperatures lower than around an AGN. The N2 ratio shown here is also affected by the presence of metal-poor stars. [N\textsc{ii}]$\lambda$6584 is generally produced in stars with higher metallicities while H$\alpha$ relies on the amount of ionized hydrogen and is strong in galaxies with hot, young stars or AGN. In regions strongly ionized by AGN, [N\textsc{ii}]$\lambda$6584 is much stronger than H$\alpha$. In Figure \ref{fig:OIII_hbeta_NII_halpha_SFR}, we see that as the SFRs and metallicity increase, there is an unsurprising increase in these ratios.


\subsubsection{[O\textsc{iii}]$\lambda$5007/H$\beta$ versus [S\textsc{ii}]$\lambda$6731/H$\alpha$}

\begin{figure}[t!]
\includegraphics[width = \columnwidth]{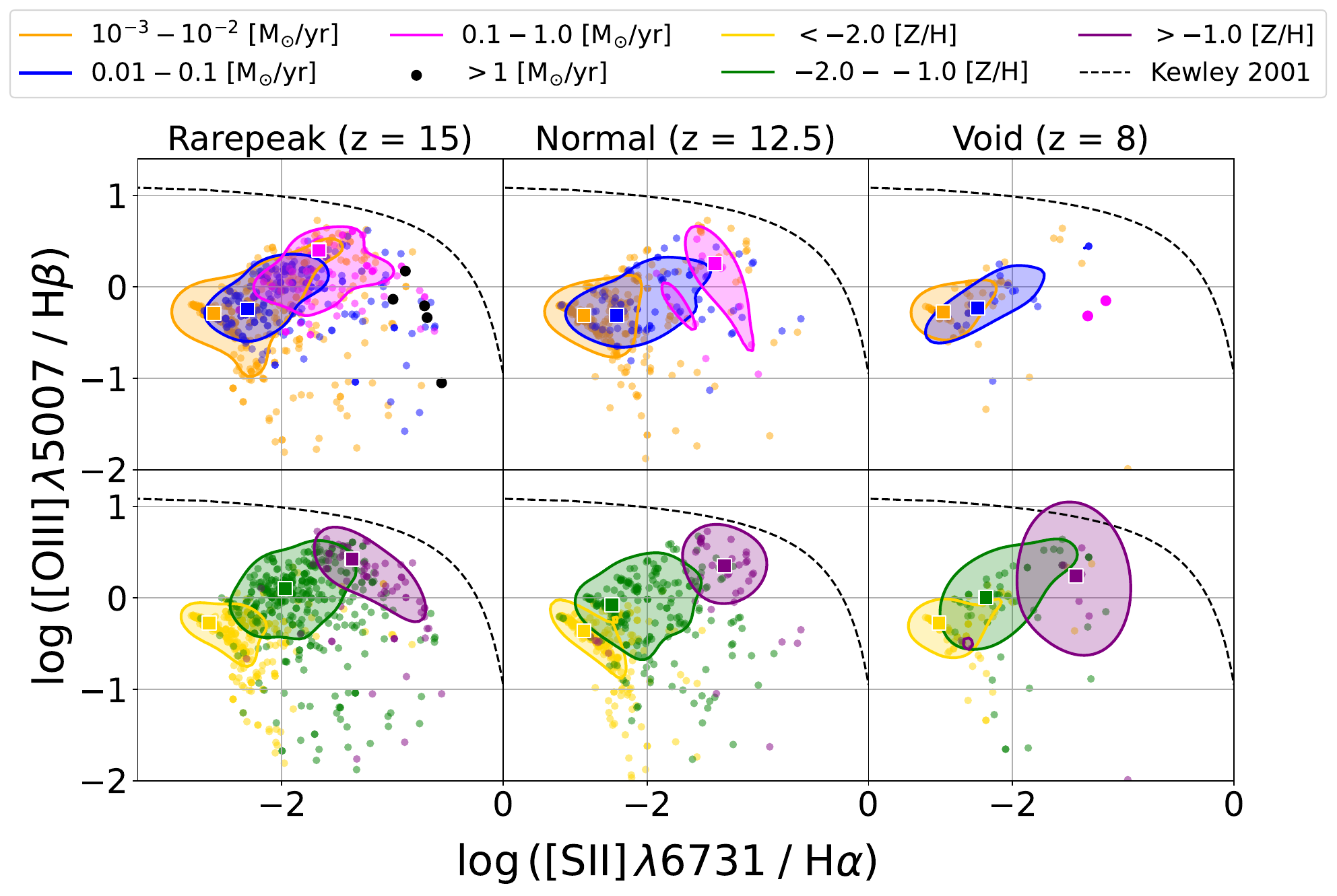}
\caption{Same as Figure \ref{fig:OIII_hbeta_NII_halpha_SFR} but for [O\textsc{iii}]$\lambda$5007/H$\beta$ ratio as a function of the [S\textsc{ii}]$\lambda$6731/H$\alpha$. 
\label{fig:OIII_hbeta_SII_halpha_SFR}}
\end{figure}

Figure \ref{fig:OIII_hbeta_SII_halpha_SFR} shows the BPT diagram of the ratios O3 and S2 in the Rarepeak, Normal, and Void region from left to right, respectively. Figure \ref{fig:OIII_hbeta_SII_halpha_SFR} is in the same format as Figure \ref{fig:OIII_hbeta_NII_halpha_SFR}. All of the galaxies fall below the Kewley line since \renaissance does not contain AGN, as the galaxies' emission lines are driven by star formation. Because of the high photon energies required to produce high  [O\textsc{iii}]$\lambda$5007 luminosities, this line is far more prominent around AGN. The [S\textsc{ii}]$\lambda6731$ luminosity is highest around AGN because it comes from areas of low ionization; this seems counterintuitive, but AGN cause farther reaching ionization in low density gas that eventually cools to lower ionization levels, creating an environment for ionizing sulfur. H$\alpha$ is strong close to star forming regions and AGN where there is dense, strongly ionized gas. Since H$\alpha$'s strength is much greater than [S\textsc{ii}]$\lambda6731$ these galaxies have an abundance of ionized gas around these young, massive stars. We again find a trend of increasing ratios as SFR and metallicity probability increase and as the ratios move towards the Kewley line. 

\subsubsection{[O\textsc{iii}]$\lambda$5007/H$\beta$ versus [O\textsc{i}]$\lambda$6302/H$\alpha$}

\begin{figure}[t!]
\includegraphics[width = \columnwidth]{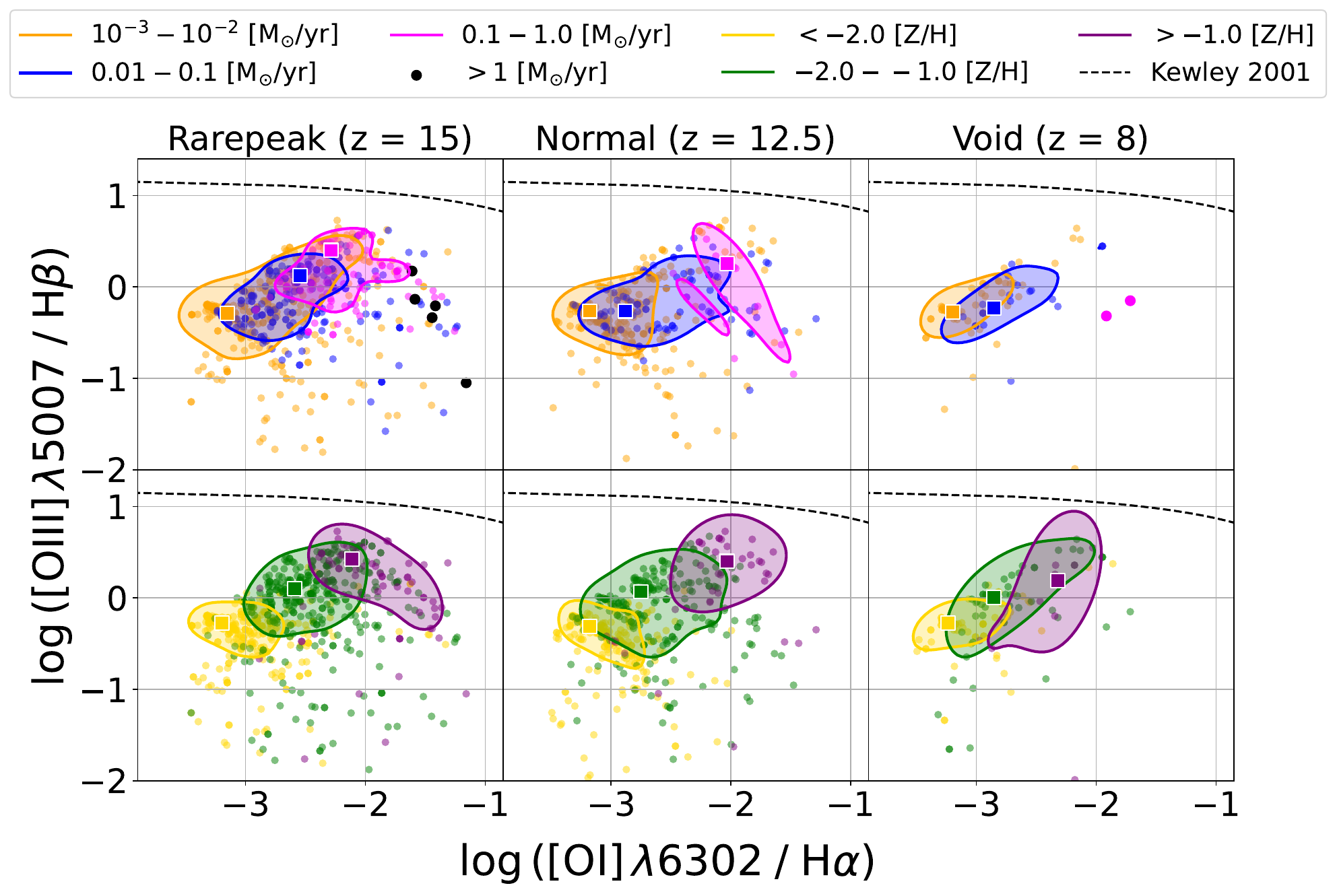}
\caption{Same as Figure \ref{fig:OIII_hbeta_NII_halpha_SFR} but for [O\textsc{iii}]$\lambda$5007/H$\beta$ ratio as a function of the [O\textsc{i}]$\lambda$6302/H$\alpha$ ratio. 
\label{fig:OIII_hbeta_OI6302_halpha_SFR}}
\end{figure}

Figure \ref{fig:OIII_hbeta_OI6302_halpha_SFR} shows the ratios of O3 and O1 in the Rarepeak, Normal, and Void region from left to right, respectively. Figure \ref{fig:OIII_hbeta_OI6302_halpha_SFR} is in the same format as Figure \ref{fig:OIII_hbeta_NII_halpha_SFR}. The O3 ratio is somewhat high in the star forming region because of the young, massive stars causing high ionization. [O\textsc{i}]$\lambda$6302 is produced in regions with extreme energies that can cause this transition in neutral hydrogen and low gas density. Strong [O\textsc{i}]$\lambda$6302 lines are associated with AGN for a similar reason as [S\textsc{ii}]$\lambda6731$; the radiation from AGN travels out to less dense, more neutral regions of gas while maintaining high energies, so the neutral oxygen can be excited, whereas H$\alpha$ is prominent in regions of high ionization. These ratios indicate strong ionization around star forming regions where significant bursty star formation occurs, consistent with what we have previously found and the fact that \renaissance does not contain AGN. We again see a trend of increasing ratios with increasing SFR and metallicity.  

\subsubsection{[O\textsc{iii}]$\lambda$5007/H$\beta$ versus [O\textsc{iii}]$\lambda$4364/[O\textsc{iii}]$\lambda$5007}

\begin{figure}[t!]
\includegraphics[width = \columnwidth]{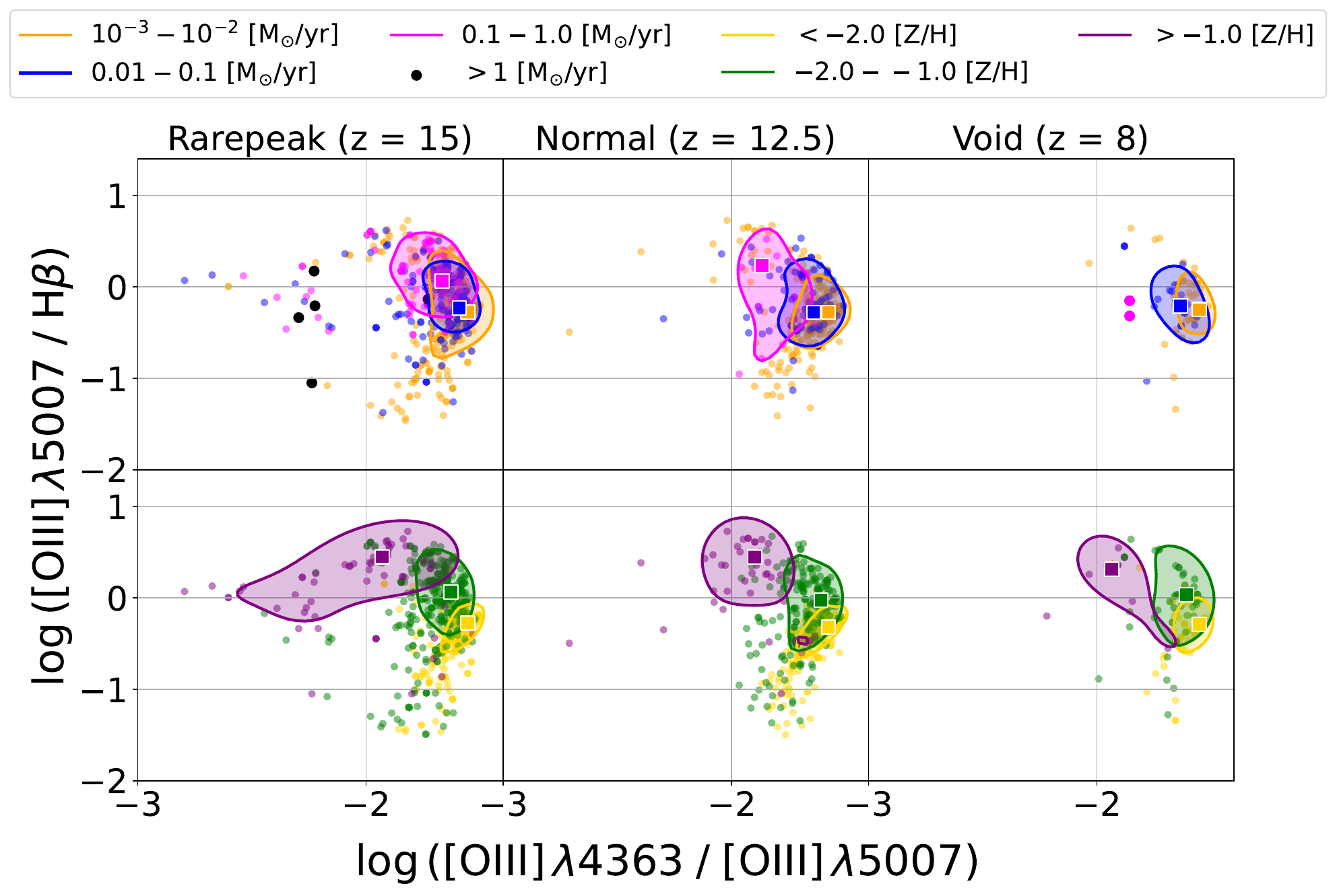}
\caption{Same as Figure \ref{fig:OIII_hbeta_NII_halpha_SFR} but for [O\textsc{iii}]$\lambda$5007/H$\beta$ as a function of [O\textsc{iii}]$\lambda$4364/[O\textsc{iii}]$\lambda$5007.
\label{fig:OIII_hbeta_OIII4363_OIII5007_SFR}}
\end{figure}

Figure \ref{fig:OIII_hbeta_OIII4363_OIII5007_SFR} shows the ratios of O3 and O33 of the galaxies for the Rarepeak, Normal, and Void regions, respectively. Figure \ref{fig:OIII_hbeta_OIII4363_OIII5007_SFR} is in the same format as Figure \ref{fig:OIII_hbeta_NII_halpha_SFR}. With increasing O33 ratio, the medians and $1\sigma$ boundaries of the SFRs and metallicities decrease slightly, although there is significant overlap between the $10^{-3} - 10^{-2}$ and $0.01 - 0.1 \ \textup{M}_{\odot}/\textup{yr}$ SFR ranges. We find that the O3 ratio increase with increasing metallicity medians. In the Rarepeak and Normal regions, the O3 ratio increases with increasing SFR, except for the overlap in the lowest SFR ranges ($10^{-3} - 10^{-2}$ and $0.01 - 0.1 \ \textup{M}_{\odot}/\textup{yr}$). In the Void region, along the O3 ratio all three SFR ranges' medians overlap closely. [O\textsc{iii}]$\lambda$4364 occurs in regions of low density gas since it is a forbidden line, and it requires higher temperatures to transition to its energy level ${}^1\textup{D}_2$, requiring an energy of $2.51$ eV and thus a temperature of $\sim 3 \times 10^4$ K, compared to [O\textsc{iii}]$\lambda$5007's transition to ${}^1\textup{S}_0$, requiring an energy of $5.35$ eV and thus a temperature of $\sim 6 \times 10^4$ K \citep{O3_energies}. Therefore, this ratio, O33, gives us insight into the temperature of the gas in the galaxy. There is minimal change in this ratio as the ratio of O3 increases, indicating the temperatures of all of the galaxies are similar despite the varying stellar populations and SFRs. The hotter galaxies tend to be in the lower metallicity range of [Z/H] $< -2$.

\subsubsection{[O\textsc{iii}]$\lambda$5007/[O\textsc{ii}]$\lambda$3727 versus [O\textsc{iii}]$\lambda$4364/[O\textsc{iii}]$\lambda$5007}

\begin{figure}[t!]
\includegraphics[width = \columnwidth]{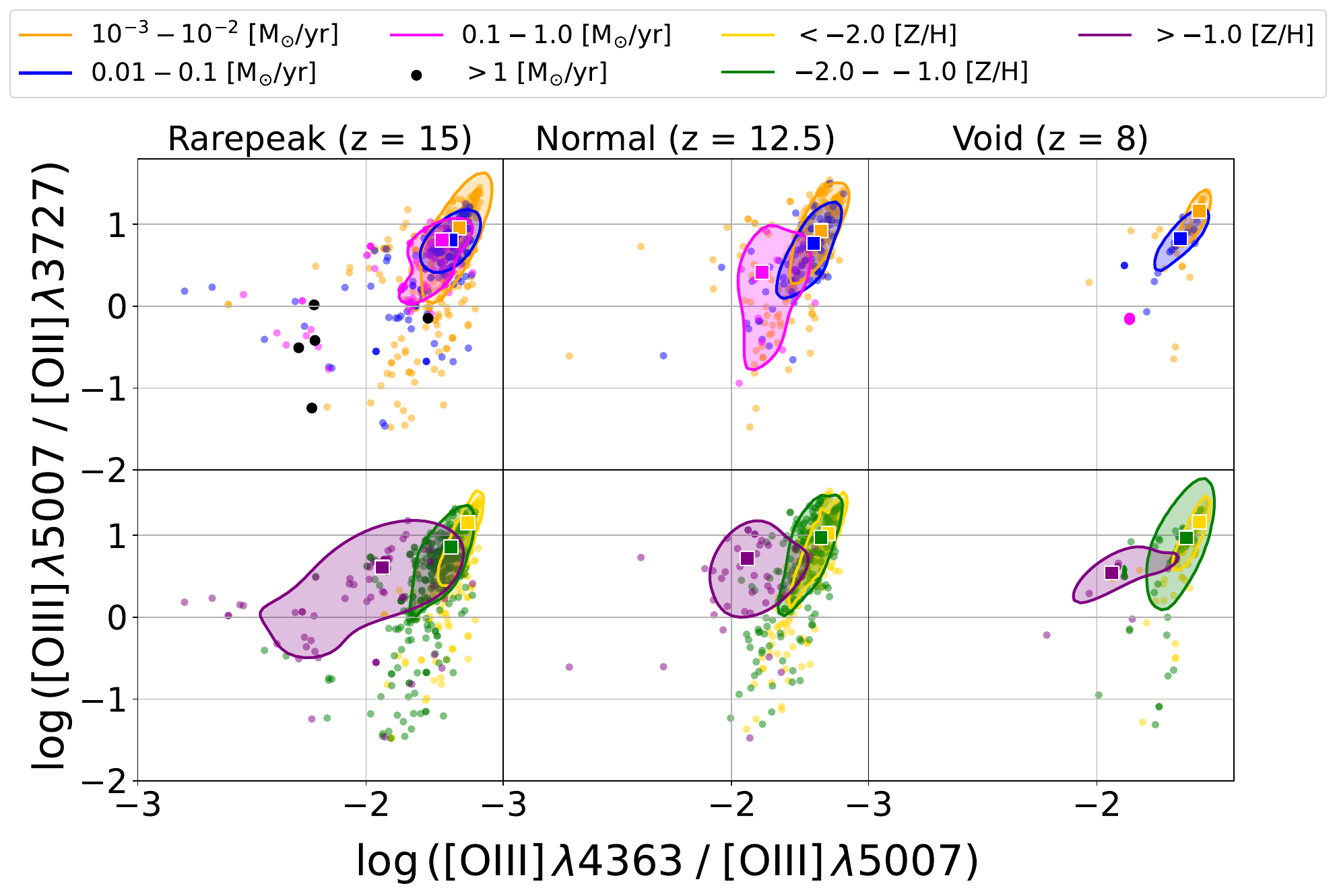}
\caption{Same as Figure \ref{fig:OIII_hbeta_NII_halpha_SFR} but for [O\textsc{iii}]$\lambda$5007/[O\textsc{ii}]$\lambda$3727 as a function of [O\textsc{iii}]$\lambda$4364/[O\textsc{iii}]$\lambda$5007.
\label{fig:OIII5007_OII3727_OIII4363_OIII5007_SFR}}
\end{figure}

Figure \ref{fig:OIII5007_OII3727_OIII4363_OIII5007_SFR} shows a BPT diagram of O32 and O33 of the galaxies for the Rarepeak, Normal, and Void regions, respectively. Figure \ref{fig:OIII5007_OII3727_OIII4363_OIII5007_SFR} is in the same format as Figure \ref{fig:OIII_hbeta_NII_halpha_SFR}. While the ratio of O33 reveals information about the temperature of the galaxies, the O32 ratio reveals the general ionization state of the galaxy with higher values equivalent to higher ionization. We find minimal trend in the SFR in each region. We find an increase in O32 as the metallicites decrease, with a close overlap in the metallicity ranges [Z/H] $< -2.0$ and [Z/H] = $[-2.0, - 1.0]$ in the Normal region. As O33 increases, the highest metallicity range ([Z/H] $> -1$) disappears in the Normal and Void regions with the two lowest metallicity ranges for these regions overlapping closely at the highest O33 ratios. 
In the Rarepeak region, O33 increases as the median metallicity decreases. Therefore, we find that, overall, an increasing ionization state and temperature of each galaxy aligns with a lower metallicity forming hotter stars and higher ionization states. However, there is still minimal change in the temperatures of the stellar surfaces as seen by the minimal change in O33 values. \par

GN-z11 has an O32 ratio of $1.32 \pm 0.05$ \citep{insight_starburst_gnz11}, and GLASS-z12 has an O32 ratio of $1.39 \pm 0.19$ \citep{evidence_extreme_ionization_glassz12}. These ratios are on the higher end of the \renaissance galaxies ratios, overlapping some of our highest values, indicating higher ionization states in these JWST galaxies than many of the \renaissance galaxies. These galaxies have some of the highest SFRs of all of the spectroscopically confirmed JWST $z > 10$ galaxies with GN-z11's SFR being $18.78^{+0.81}_{-0.69} \ \textup{M}_{\odot} \ \textup{yr}^{-1}$ \citep{Bunker_2023} and GLASS-z12's SFR being $19^{+14}_{-10} \ \textup{M}_{\odot} \ \textup{yr}^{-1}$ \citep{bakx_glass}, leading to a strongly ionized ISM, making their high ratio somewhat expected. The study into GN-z11's emission line ratios in \cite{insight_starburst_gnz11} finds that GN-z11 is a compact galaxy with bursty star formation and low metallicity, likely due to starbursts over AGN. \cite{evidence_extreme_ionization_glassz12} does not conclude that GLASS-z12 is either most likely powered by an AGN or starbursts, but \cite{glass_z12_emission_lines} finds that GLASS-z12 is likely powered by starbursts. We again highlight that these JWST galaxies are beyond the mass range of the \renaissance galaxies with both having a stellar mass $> 10^8 \ \textup{M}_{\odot}$, so the \renaissance galaxies should be treated as these JWST $z > 10$ galaxies' low mass counterparts, rather than as direct comparisons. \par

\subsubsection{[Ne\textsc{iii}]$\lambda$3869/[O\textsc{ii}]$\lambda$3727 versus [O\textsc{iii}]$\lambda$4364/[O\textsc{iii}]$\lambda$5007}

\begin{figure}[t!]
\includegraphics[width = \columnwidth]{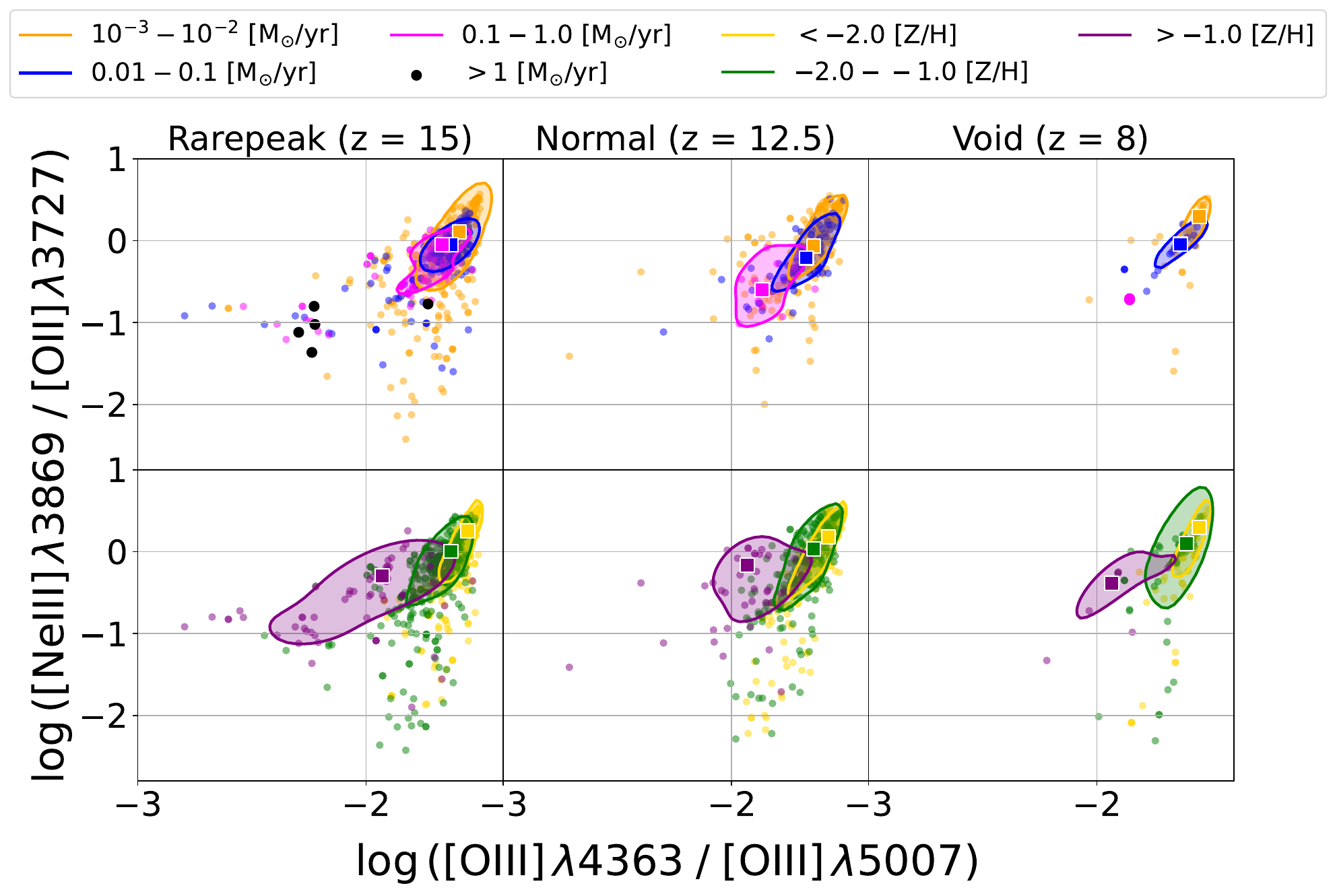}
\caption{Same as Figure \ref{fig:OIII_hbeta_NII_halpha_SFR} but for [Ne\textsc{iii}]$\lambda$3869/[O\textsc{ii}]$\lambda$3727 as a function of the [O\textsc{iii}]$\lambda$4364/[O\textsc{iii}]$\lambda$5007. 
\label{fig:NeIII3869_OII3727_OIII4363_OIII5007_SFR}}
\end{figure}

Figure \ref{fig:NeIII3869_OII3727_OIII4363_OIII5007_SFR} shows a BPT diagram of Ne3O2 and O33 of the galaxies for the Rarepeak, Normal, and Void regions, respectively. Figure \ref{fig:NeIII3869_OII3727_OIII4363_OIII5007_SFR} is in the same format as Figure \ref{fig:OIII_hbeta_NII_halpha_SFR}. There is minimal trend in the SFR for both the Ne3O2 and O33 lines. We calculate the ratio of Ne3O2 for GS-z11-0 from the emission line luminosities given in \cite{GS_z11_Ne_O} finding a ratio of $0.16 \pm 0.09$. The ratio for GN-z11 is $1.12 \pm 0.13$ \citep{Bunker_2023}, and the ratio for GLASS-z12 is $0.37 \pm 0.18$ \citep{evidence_extreme_ionization_glassz12}. These values are on the very high end of the \renaissance galaxies Ne3O2 ratios, with GN-z11's value being far beyond any of the \renaissance galaxies' ratios. As previously stated, GLASS-z12 and GN-z11 have some of the highest SFRs among the $z>10$ JWST galaxies, so it is consistent with expectations that they have emission lines indicating high ionization states. While GS-z11-0 does not have a particularly high SFR at $2.03^{+0.25}_{-0.21} \ \textup{M}_{\odot} \ \textup{yr}^{-1}$ \citep{robertson_2022, harikane_spectroscopic_constraints} as compared with GN-z11 and GLASS-z12, its placement in this BPT diagram aligns with a lower ionization state and is similar to the galaxies with the highest SFRs in the \renaissance Simulations. Both of these galaxies are beyond the stellar mass range of \renaissance at $> 10^8 \ \textup{M}_{\odot}$ The comparison of the SFRs of the JWST $z > 10$ galaxies and the \renaissance Simulations can be seen in Paper I. \par

As the metallicity decreases, the medians of NeO2 and O33 increase slightly. We reiterate that an increasing ratio of O33 corresponds to an increasing temperature. The ratio Ne3O2 is a useful ratio for determining the ionization parameter of high redshift galaxies because it is minimally affected by reddening \citep{Levesque_Ne_emission_line}. Ne3O2 does continue to have a wide spread like O33 aligning with the varying stellar ages in the galaxies. Overall, we find that as the SFR and metallicity decrease, the temperature of the galaxies increases and the ionization parameter of the galaxies increases. Again, there is minimal change in the temperature over various ionization parameters. \par

\subsubsection{[Ne\textsc{iii}]$\lambda$3869/H$\alpha$ versus [O\textsc{ii}]$\lambda$3727/H$\alpha$}

\begin{figure}[t!]
\includegraphics[width = \columnwidth]{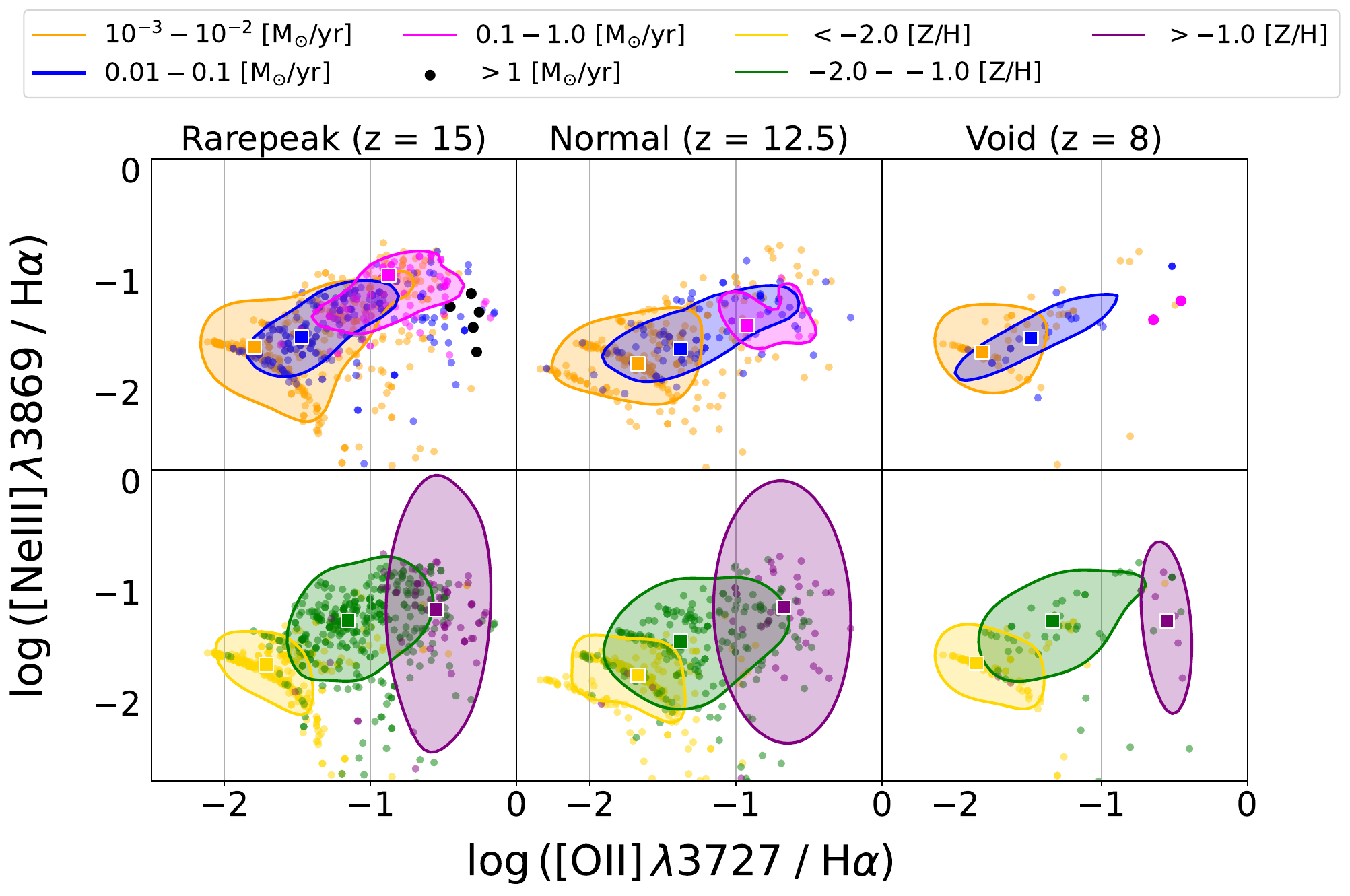}
\caption{Same as Figure \ref{fig:OIII_hbeta_NII_halpha_SFR} but for [Ne\textsc{iii}]$\lambda$3869/H$\alpha$ as a function of the [O\textsc{ii}]$\lambda$3727/H$\alpha$. 
\label{fig:NeIII3869_halpha_OII3727_halpha_SFR}}
\end{figure}

Figure \ref{fig:NeIII3869_halpha_OII3727_halpha_SFR} shows the ratios Ne3 and O2 for the Rarepeak, Normal, and Void regions. Figure \ref{fig:NeIII3869_halpha_OII3727_halpha_SFR} is in the same format as Figure \ref{fig:OIII_hbeta_NII_halpha_SFR}. The [Ne\textsc{iii}]$\lambda$3869 line is strongest in areas of high ionization, like AGN and young, massive star formation. \renaissance contains a population of compact galaxies with bursty metal-poor star formation leading to higher photon energies, and therefore, a more luminous [Ne\textsc{iii}]$\lambda$3869 line. This line indicates the strength of the energy causing the ionization while H$\alpha$ is proportional to the amount of ionization. Our ratio of Ne3 is close to $10^{-1}$, indicating high amounts of ionization powered by the harder spectra from metal-poor stars. There is very little change in this ratio as O2 increases. At a variety of SFRs and metallicities, there are galaxies with a ratio of Ne3 around $10^{-2}$, which are undergoing a quiescent phase. The ratio O2 gives us insight into the ionization state and metallicity of the gas. [O\textsc{ii}]$\lambda$3727 does not require the high energies to ionize that [O\textsc{iii}] requires. As SFR increases, we find an increase in the O2 ratios of the galaxies, arising from the boost in ionizing radiation. As the metallicity increases, O2 increases as well since the amount of oxygen increases. \par

\subsubsection{[O\textsc{iii}]$\lambda$5007/[O\textsc{ii}]$\lambda$3727 versus ([O\textsc{ii}]$\lambda$3727 + [O\textsc{iii}]$\lambda$5007)/H$\beta$}

\begin{figure}[t!]
\includegraphics[width = \columnwidth]{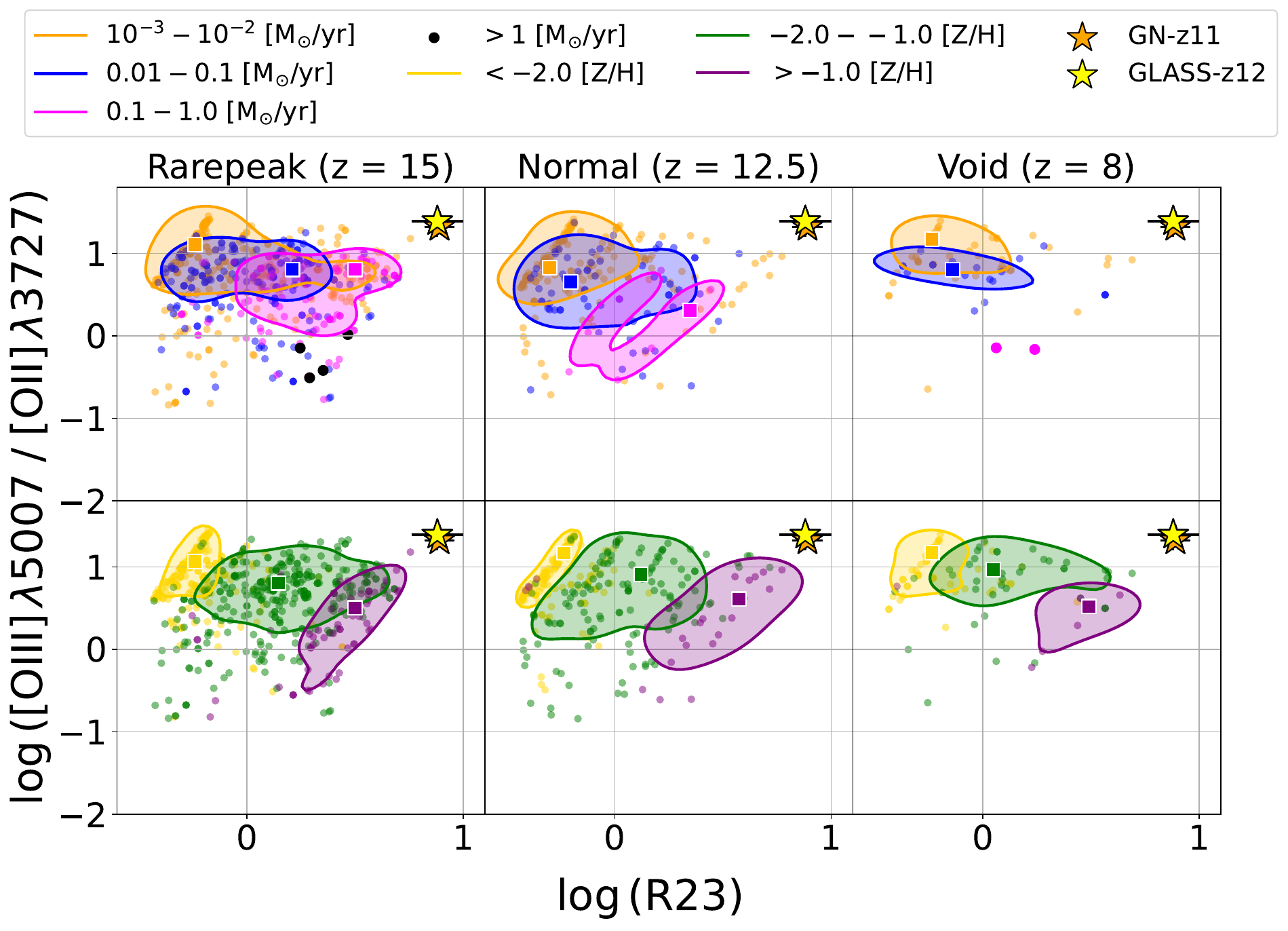}
\caption{Same as Figure \ref{fig:OIII_hbeta_NII_halpha_SFR} but for [O\textsc{iii}]$\lambda$5007/[O\textsc{ii}]$\lambda$3727 as a function of the ([O\textsc{ii}]$\lambda$3727 + [O\textsc{iii}]$\lambda$5007)/H$\beta$ (R23).
\label{fig:R23_OIII5007_OII3727_SFR}}
\end{figure}

Figure \ref{fig:R23_OIII5007_OII3727_SFR} shows the ratios O32 and R23 for the Rarepeak, Normal, and Void regions, respectively. Figure \ref{fig:R23_OIII5007_OII3727_SFR} is in the same format as Figure \ref{fig:OIII_hbeta_NII_halpha_SFR}. There is an overall large spread in the galaxies in this Figure. The medians of O32 marginally decrease with increasing SFRs and metallicities. A larger O32 ratio indicates more high energy photons are produced by the stars to doubly ionize oxygen, creating more [O\textsc{iii}] emission than [O\textsc{ii}]. We find higher ratios of O32 at lower SFRs indicative of the younger stellar population in the low-mass end of the \renaissance galaxies. The higher ratio aligns with lower metallicity stars, which have hotter surface temperatures and, therefore, produce harder spectra than their higher metallicity counterparts. R23 probes the total ionized oxygen with respect the total recombination of hydrogen. As SFR and metallicity increases, we find a clear increase in R23, arising from more evolved galaxies. \par 

GN-z11 has an O32 ratio of $1.32 \pm 0.05$ and an R23 ratio of $0.89 \pm 0.07$ \citep{insight_starburst_gnz11}, and GLASS-z12 has an O32 ratio of $1.39 \pm 0.19$ and an R23 ratio of $0.88 \pm 0.12$ \citep{evidence_extreme_ionization_glassz12}. These high O32 values support the existence of strong low-metallicity star formation in these young galaxies. These JWST galaxies have higher R23 values than the \renaissance galaxies. If the increasing R23 trend continues with increasing SFR in the \renaissance Simulations, the observed R23 values will fall on this trend indicating that the Rarepeak region \renaissance galaxies could evolve into galaxies similar to $z >10$ JWST galaxies. In the Normal and Void regions, this trend sheds light on the low mass counterparts to the JWST galaxies. This points to the galaxies maintaining nascent qualities as they age, a trend we found in Paper I. \par  

\subsection{O32}

\begin{figure*}[t!]
\includegraphics[width = \textwidth]{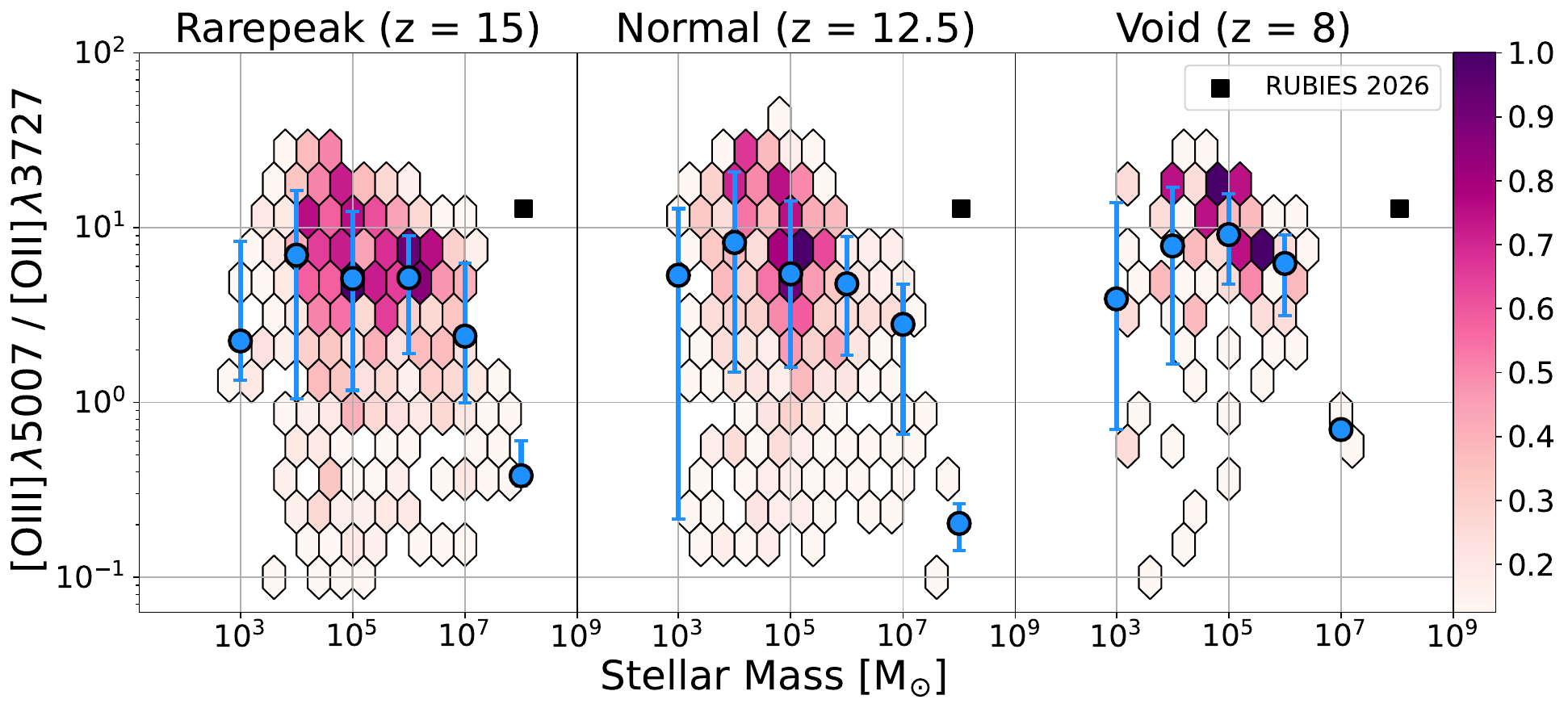}
\caption{[O\textsc{iii}]$\lambda$5007/[O\textsc{ii}]$\lambda$3727 as a function of the stellar mass of Pop II stars. The hexbins are normalized to one with the maximum number of galaxies in a hexbin in each region being $26$, $22$, and $8$ for the Rarepeak, Normal, and Void regions, respectively, and the blue points are the medians of the O32 galaxies with $1\sigma$ error bars. The black square represents the median of the RUBIES data around $10^8 \ \textup{M}_{\odot}$ taken from \citet{cleri2026rubiesevolutionionizationparameter}. We do not include O32 values below $10^{-2}$.
\label{fig:O32_stellar_mass}}
\end{figure*}

Figure \ref{fig:O32_stellar_mass} shows O32 as a function of stellar mass with hexbins representing the normalized number of galaxies and blue points showing the median of O32 in 1 dex wide bins with $1\sigma$ error bars. The black square represents the median of the RUBIES ($3 \lesssim z \lesssim 9$) O32 ratio for galaxies with $ \textup{M}_* = 10^8 \ \textup{M}_{\odot}$ \citep{cleri2026rubiesevolutionionizationparameter}. We find our medians lack any trend while the RUBIES data shows a trend of decreasing O32 with increasing stellar mass; however, their value of O32 at $10^8 \ \textup{M}_{\odot}$ is much higher at $12.87$ than we find at our highest stellar mass of  $10^7 \ \textup{M}_{\odot}$ with O32 = $0.71$, $0.29$, and $0.69$ in the Rarepak, Normal, and Void region, respectively. This difference is likely a product of \renaissance's lack of galaxies with similar masses and due to differing redshift ranges, with \renaissance's highest stellar mass in Rarepeak as $5.88 \times 10^7 \ \textup{M}_{\odot}$, in Normal as $6.53 \times 10^7 \ \textup{M}_{\odot}$, and in Void as $1.68 \times 10^7 \ \textup{M}_{\odot}$. These most massive galaxies have SFRs of $1.17$, $0.74$, and $0.18 \ \textup{M}_{\odot}/\textup{yr}$ and sSFRs of $1.98 \times 10^{-8}$, $1.14 \times 10^{-8}$, and $1.09 \times 10^{-8} \textup{yr}^{-1}$ in the Rarepeak, Normal, and Void regions, respectively, which is not as high as some of the other sSFRs of both the RUBIES and \renaissance galaxies. Combining the RUBIES trend with our findings, the O32 trend does not continue to smaller galaxies, but their medians reach a floor of $\sim 3$ at $\textup{M}_* \lesssim 10^{7} \ \textup{M}_{\odot}$. In general, there is a high variance in the O32 values at any given stellar mass, with most of the galaxies falling in the range of O32 ratios of $1 - 30$ in each region. For a discussion on the mass-metallicity relationship in \renaissance, see \citet{renaissance_scaling_relations} and \citet{ renaissance_emission_lines}. \par

\begin{figure*}[t!]
\includegraphics[width = \textwidth]{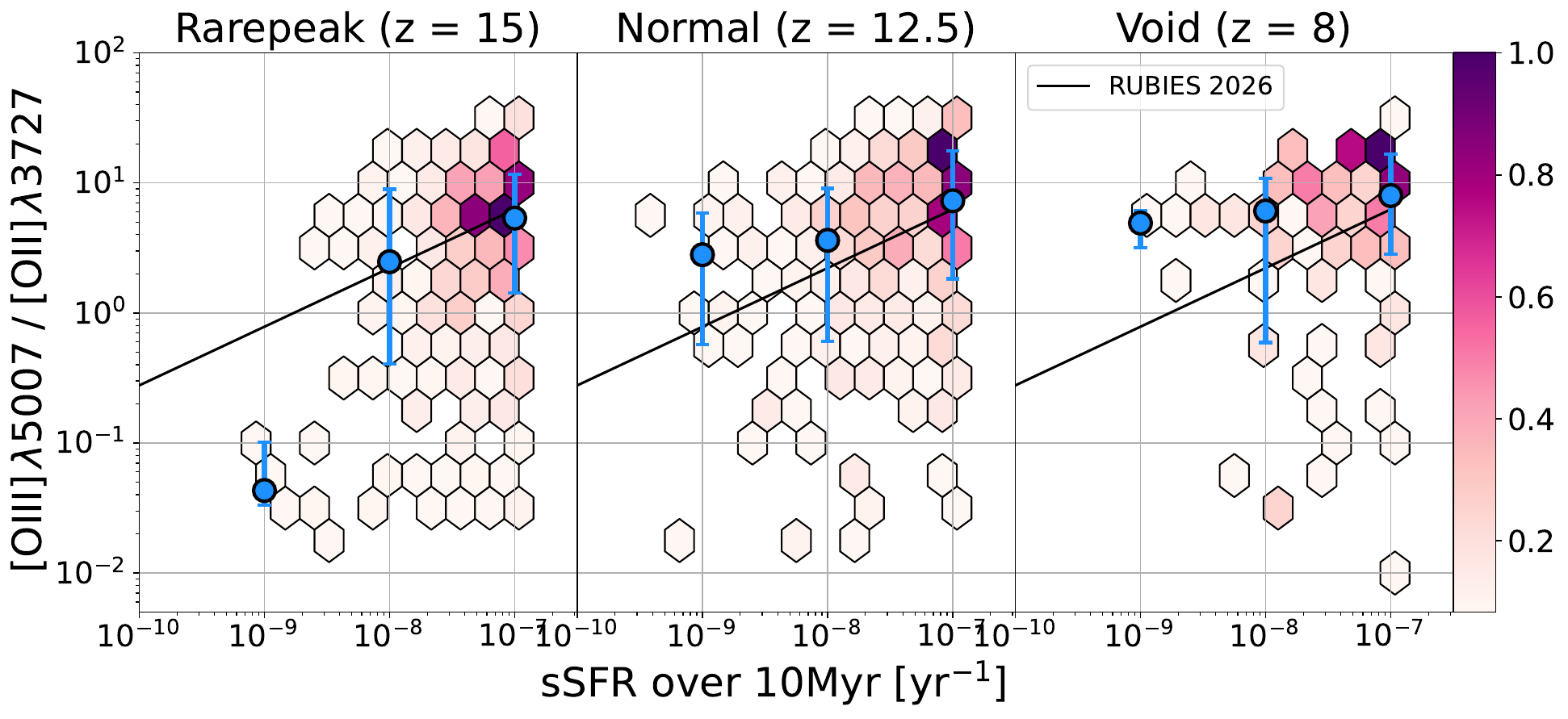}
\caption{[O\textsc{iii}]$\lambda$5007/[O\textsc{ii}]$\lambda$3727 as a function of the sSFR. The hexbins are normalized to one with the maximum number of galaxies in a hexbin in each region being $84$, $49$, and $12$ for the Rarepeak, Normal, and Void regions, respectively, and the blue points are the medians of the O32 galaxies with $1\sigma$ error bars. The black line represents the median of the RUBIES data taken from \citet{cleri2026rubiesevolutionionizationparameter}. We do not include O32 values below $10^{-2}$.
\label{fig:O32_sSFR}}
\end{figure*}

Figure \ref{fig:O32_sSFR} shows O32 as a function of sSFR with hexbins representing the normalized number of galaxies and blue points showing the median of O32 in 1 dex wide bins with $1\sigma$ error bars. The black line represents the median O32 values of the RUBIES galaxies \citep{cleri2026rubiesevolutionionizationparameter}. Even with the large variance in O32, we see a trend generally similar to the RUBIES trend with the median O32 increasing with sSFR, though this increasing trend is shallower in the Void region. The RUBIES trends fall within our $1\sigma$ ranges with the exception of the $10^{-9} \ \textup{yr}^{-1}$ galaxies in the Rarepeak and Void, where we have very few galaxies. Physically, this trend demonstrates that the strongest star formation events relative to the galaxy mass result in higher temperatures and ionization states, but due to the large spreads, it is difficult to accurately correlate this physical quantity (sSFR) to an observable (O32) alone. \par

\section{Discussion}
\label{discussion}

\subsection{Comparison with other work}
\label{comparison}

\begin{figure}[t]
\includegraphics[width = \columnwidth]{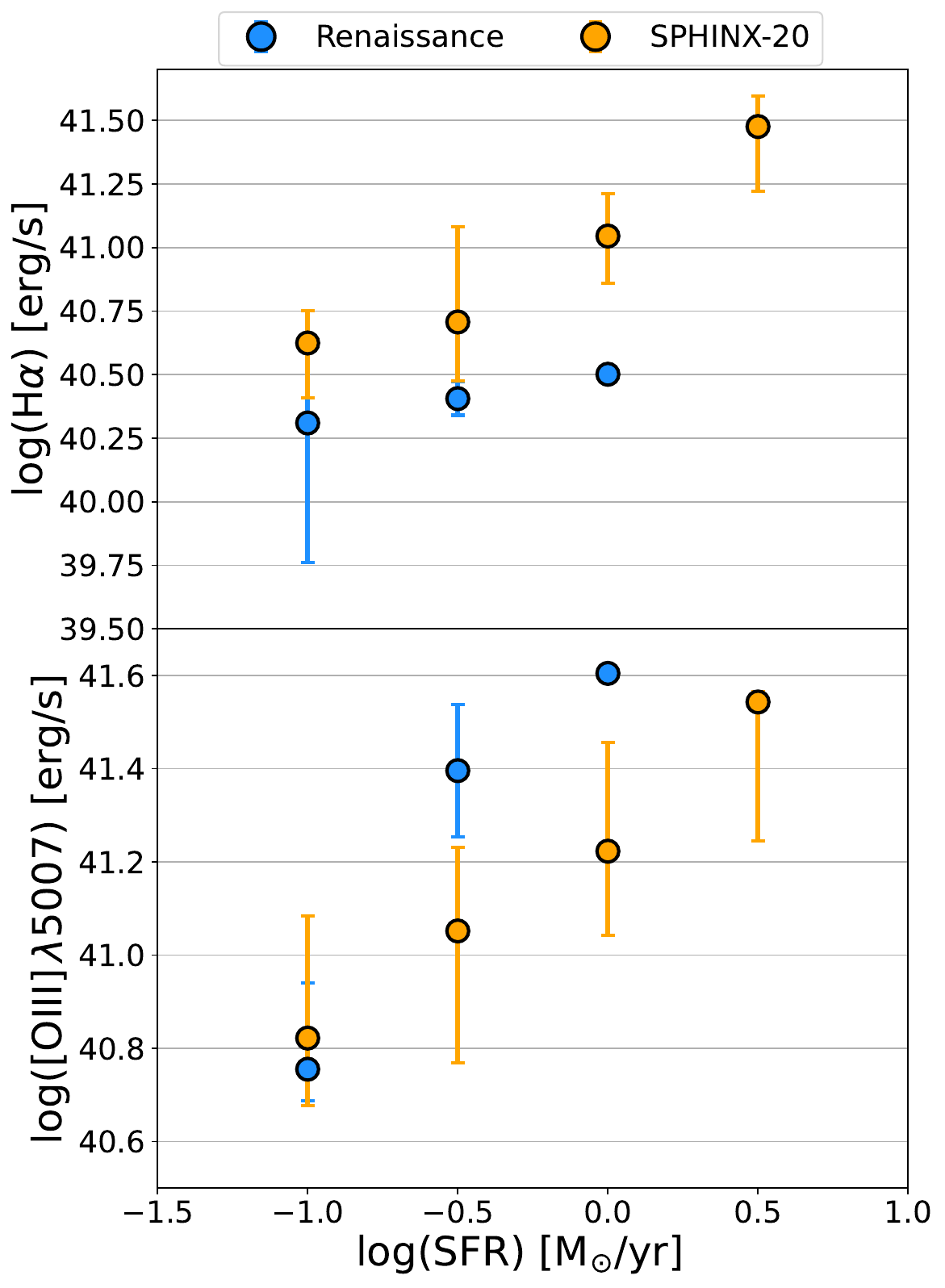}
\caption{Comparison of \renaissance's emission lines [O\textsc{iii}]$\lambda$5007 and H$\alpha$ as a function of SFR with \textsc{sphinx}$^{20}$, another high redshift galaxy simulation. The only region of \renaissance included in this comparison is the Normal region at $z = 12.5$. Both SFRs are over $10$ Myr.
\label{fig:comparisons}}
\end{figure}

Figure \ref{fig:comparisons} shows a comparison between \renaissance's Normal region's and \textsc{sphinx}$^{20}$'s \citep{sphinx_intro, sphinx_intro2, sphinx} emission lines [O\textsc{iii}]$\lambda$5007 and H$\alpha$ as a function of SFR over $10$ Myr. We only include \sphinx here despite the abundance of high redshift simulations because they have available emission lines with which we can compare. The \sphinx data is at $z = 10$ while the \renaissance data is at $z = 12.5$ for the Normal region. While \sphinx's SFRs and stellar masses are on the higher end of our data, we still find good agreement for H$\alpha$. For [O\textsc{iii}]$\lambda$5007, we find strong agreement at SFR = $0.1 \ \textup{M}_{\odot}\textup{yr}^{-1}$, but \sphinx decreases more than \renaissance at higher SFRs. This is likely due to our lack of higher mass galaxies, and, therefore, a smaller sample at SFR $\geq 1 \ \textup{M}_{\odot}\textup{yr}^{-1}$. 

\subsection{Caveats}
In this paper, we present the luminosities of emission lines H$\alpha$ and [O\textsc{iii}]$\lambda5007$, along with multiple emission line ratios of the first generations of galaxies in the \renaissance Simulations. While we have found these galaxies to be insightful low mass counterparts to the spectroscopically confirmed $z > 10$ JWST galaxies, we note some important caveats. The \renaissance galaxies do not contain AGN, so we are not able to directly comment the effects of AGN in these early galaxies. Furthermore, \powderday does not currently have input Pop III stellar model spectra, so it bins the Pop III stars into the lowest metallicity bin. \par

We choose a present-day dust model because of uncertainties in the dust in the early Universe. Some studies suggest that dust in the early Universe is mainly produced by supernova ejecta and asymptotic giant branch stars, along with the IMF determining the dust model (for a review, see \citet{schneider_dust_review}); these supernova ejecta would likely create a constant dust-to-stellar mass ratio at $z > 6$ \citep{mckinney_dust_sn}. A study focused on the REBELS high-z found that the dust content can be modeled without extreme dust prescriptions \citep{palla_alma_dust}. However, these studies and others suggest that dust in the early Universe is not yet well constrained and further work need to be done.  \par 

We note that the \renaissance Simulations do not include individual star particles but, rather, have stellar clusters that follow a Salpeter IMF. This choice of Salpeter IMF does not affect our results here as we chose a Kroupa IMF for \fsps, and the Salpeter IMF in the \renaissance galaxies only affects the treatment of feedback \citep{wise_birth_2011}. The Kroupa IMF that we choose leads to the loss of lower mass stars and may not be a perfect representation of the IMF. Additionally, \renaissance does not include stellar binaries, which causes a decline in ionization luminosity over time and stronger feedback, leading reionization to occur at $z = 7$ and higher escape fractions, resulting in a change in SFRs and feedback efficiency \citep{sphinx_intro}. \par 

We also note \renaissance does not contain magnetohydrodynamics, protostellar feedback, or cosmic rays. Including MHD can increase the escape of LyC photons by $10 - 20\%$ \citep{sphinx_mhd}. A \sphinx study found that including only cosmic rays regulates galaxy growth to agree with observations, but only including supernova regulated galaxy growth as well. However, only including cosmic rays led to an incomplete reionization history, a LyC escape fraction that was too low compared with observations, and a neutral gas fraction that was too high compared with observations \citep{cosmic_rays}. In a simulation of low metallicity stellar clusters, \citet{protostellar_IMF} found that as protostellar feedback affects the shape of the IMF, leading to a transition from a Salpeter-type to a top-heavy IMF as metallicity decreases, and reducing the number of low mass stars ($\textup{M}_* \lesssim 1 \ \textup{M}_{\odot}$) at all metallicities. As metallicity decreases, they also found a reduction in star formation efficiency. \par 

The \renaissance galaxies cannot be directly compared with the $z > 10$ JWST galaxies because many of them fall below the JWST's sensitivity limit of the Near-Infrared Spectrograph (NIRSpec) \citep{nirspec}, due to their low stellar masses and, thus, luminosities. For those JWST galaxies with emission lines available with which we can compare, they are more massive, high higher SFRs, and generally lower redshifts of than the \renaissance Simulations. The JWST galaxies have log($\textup{M}_*/\textup{M}_{\odot}$) in the range of $7.76^{+0.12}_{-0.11}$ for GS-z10-0 to $8.73^{+0.06}_{-0.06}$ for GN-z11 while the largest \renaissance galaxies have log($\textup{M}_*/\textup{M}_{\odot}$) $\sim 7.5$. The JWST $z > 10$ galaxies have SFRs in the range of $1.08^{+0.27}_{-0.20} \ \textup{M}_\odot \ \textup{yr}^{-1}$ for GS-z13-0 to $22.26^{+4.24}_{-3.84} \ \textup{M}_\odot \ \textup{yr}^{-1}$ for GS-z14-0, while the \renaissance galaxies have SFRs up to $1 \ \textup{M}_\odot \ \textup{yr}^{-1}$. However, we do find that the \renaissance galaxies lie on similar trends, if extrapolated. \par

\subsection{Outlook}
In Paper I, we determined the photometry and sizes of the \renaissance galaxies using the mock observations calculated with \powderday. In this paper, we present their emission line luminosities and ratios calculated with \cloudy, giving insight into the expected emission lines for these high redshift galaxies. While JWST has not observed many of these emission lines because of the faint nature of the first galaxies, they may still be observed by JWST in future lensed campaigns or other telescopes, like the Roman Space Telescope \citep[e.g.][]{Roman_proceeding}. \par 

While \renaissance currently includes Pop III stars, they have not been included in this paper or Paper I, but we will include Pop III stellar contributions to our mock observations in a future study. It is worth noting that Pop III stars will be a challenge to observe with JWST because they go are short-lived, thus abruptly transitioning the galaxy into a Pop II galaxy from the supernova's chemical enrichment and allowing only minimal time where Pop III stars dominate. Despite their challenge to observe, studying Pop III stars is invaluable in creating a complete picture of the assembly histories of the high redshift JWST observations, and while JWST may not successfully observe Pop III stars or their supernovae, the Roman Space Telescope may due to its larger field of view, allowing it to observe more galaxies than JWST. The Near-Infrared Camera (NIRCam), JWST's primary imager, has a wavelength range of $0.6 - 5 \mu\textup{m}$ and a field of view of $0.0027$ square degrees \citep{NIRCam_performance} The Roman Space Telescope has a sensitivity range of $0.5 - 2.3 \mu\textup{m}$ \citep{Roman_proceeding}, and a field of view range of $0.28$ square degrees increasing the chances to observe a Pop III transient. \par

In general, we find that the \renaissance galaxies are useful in predicting the characteristics of high redshift galaxies in more nascent stages, enhancing our understanding of the earliest stages of galaxy formation. Our findings may be useful in guiding and interpreting future JWST and Roman Space Telescope studies, indicating expected emission lines at high redshifts. \par

\section{Conclusion}
\label{conclusion}
We report on emission line predictions from the first generation galaxies in the \renaissance Simulations. For the first emission lines that have been detected with JWST at $z \geq 10$, we find that the \renaissance galaxies have emission line strengths and ratios that transition into these more massive JWST galaxies; although, our galaxies are not a direct comparison to these JWST $z > 10$ galaxies. These low-mass galaxies have bursty star formation, producing a wide range of emission line luminosities and ratios. In general, our simulations align well with \sphinx, although we have limited direct comparisons with them and with the emission lines found in the RUBIES JWST survey. An overview of our findings are as follows: 

\begin{itemize}
    \item The majority of the galaxies have an H$\alpha$ luminosity above the lower redshift H$\alpha$-SFR relation \citep{halpha_line_real} arising from the low-metallicity stellar populations, with $85\%$ of the galaxies above the lower redshift  H$\alpha$-SFR relation. For the [O\textsc{iii}]$\lambda$5007 versus SFR, we find a power law with a slope of $1.36$, $1.47$, and $1.52$ for the Rarepeak, Normal, and Void regions. 
    \item In the O3-N2, O3-S2, and O3-O1 BPT diagrams, all of the \renaissance galaxies fall within in the star forming area and display clear trends with SFR and metallicity, albeit with large variations from the bursty star formation.
    \item The \renaissance galaxies have ranges of log(O32) = $[-1.5, 1.5]$ and an log(R23) = $[-0.5, 1]$ in all regions. GN-z11 has a log(O32) = $1.32 \pm 0.05$ and a log(R23) = $0.89 \pm 0.07$ \citep{insight_starburst_gnz11}, and GLASS-z12 has a log(O32) = $1.39 \pm 0.19$ and a log(R23) = $0.88 \pm 0.12$ \citep{evidence_extreme_ionization_glassz12}, putting these two galaxies on the higher end of the \renaissance galaxies O32 ratios and beyond \renaissance's R23 ratios. These two galaxies have some of the highest SFRs of any of the $z > 10$ JWST galaxies at $18.78^{+0.81}_{-0.69} \ \textup{M}_{\odot} \ \textup{yr}^{-1}$ for GN-z11 \citep{Bunker_2023} and $19.00^{+14.00}_{-10.00} \  \textup{M}_{\odot} \ \textup{yr}^{-1}$ for GLASS-z12 \citep{bakx_glass}, while \renaissance's SFR only reaches $2 \ \textup{M}_\odot \ \textup{yr}^{-1}$. We find the \renaissance galaxies with O32 and R23 ratios closest to the JWST galaxies fall in the highest range of SFR at $0.1 - 1.0 \ \textup{M}_\odot \ \textup{yr}^{-1}$ and in the group with [Z/H] $> -1$. Some of the \renaissance galaxies with the highest O32 ratios overlapping the JWST galaxies have bursty star formation events ionizing and heating the ISM. Overall, the \renaissance galaxies follow the observed trends, if extrapolated to lower stellar masses, suggesting that they behave similarly to their more massive counterparts. 
    \item The \renaissance galaxies have a log(Ne3O2) = $[-2.5, 0.5]$, compared to ratios of $0.16 \pm 0.09$, $1.12 \pm 0.13$, and $0.37 \pm 0.18$ for GS-z11-0 \citep{GS_z11_Ne_O}, GN-z11 \citep{Bunker_2023}, and GLASS-z12 \citep{evidence_extreme_ionization_glassz12}, respectively. GS-z11-0's lower ratio aligns with its lower SFR compared to the other observed galaxies. The $z > 10$ JWST galaxies are on the higher end of the \renaissance Simulations' range with its limited scope of the most massive galaxies at $z > 10$. 
    \item We confirm that increasing metal line strength aligns with increasing metallicity, as seen in the S2 and O1 ratios, and as SFR increases, the ratios determining ionization parameters increase, such as R23, Ne3, and O3. As SFR decreases, ratios with higher energy transitions like O32 marginally increase. 
\end{itemize}

The \renaissance Simulations have proven to be a useful tool in predicting observables for the first galaxies, with this study of \renaissance's emission lines showing that the \renaissance Simulations follow similar trends and values as the available observed emission lines, making \renaissance a useful resource for the observable properties of nascent galaxies. As JWST continues its observations and future telescopes are commissioned, the \renaissance galaxies' will help pave the way for expectations in future observational campaigns of the highest redshift galaxies \citep{community2026multicycletreasuryprogramessential}.

\section{Data Accessibility}
The data described in this paper and further information on the \renaissance Simulations is available at \url{https://www.firstgalaxies.physics.gatech.edu/}. 
\begin{acknowledgments}
We acknowledge funding support from NSF grants AST-2108020 and AST-2510197 and NASA grant 80NSSC21K1053. The analysis for this work was performed on the Phoenix cluster within Georgia Tech's Partnership for an Advanced Computing Environment (PACE). The \textit{Renaissance} simulations were performed on Blue Waters operated by the National Center for Supercomputing Applications (NCSA) with PRAC allocation support by the NSF (awards ACI-0832662, ACI-1238993, and ACI-1514580). This research is part of the Blue Waters sustained-petascale computing project, which is supported by the NSF (awards OCI-0725070 and ACI-1238993) and the state of Illinois. Blue Waters was a joint effort of the University of Illinois at Urbana-Champaign and its NCSA. The freely available astrophysical analysis code \texttt{yt} \citep{yt} and plotting library \texttt{matplotlib} \citep{matplotlib} were used to construct numerous plots within this paper. Computations described in this work were performed using the publicly available \texttt{Enzo} code, which is the product of a collaborative effort of many independent scientists from numerous institutions around the world.
\end{acknowledgments}

\bibliography{sample701}{}
\bibliographystyle{aasjournalv7}



\end{document}